\pdfoutput=1
\documentclass[iicol,pdflatex,sn-mathphys-num]{sn-jnl}
\usepackage{amsmath,amssymb,bm}
\usepackage{graphicx}
\usepackage{booktabs}
\usepackage{array}
\usepackage{longtable}

\hypersetup{colorlinks=true,linkcolor=blue,citecolor=blue,urlcolor=blue}
\hypersetup{pdftitle={Spectral filtering of amplitude-dependent directions in free-decay model reduction},pdfauthor={D. Chelidze, D. L. Stein},pdfkeywords={reduced-order modeling, characteristic value decomposition, proper orthogonal decomposition, nonlinear normal modes, subspace containment, free-decay identification}}
\providecommand{\doi}[1]{}
\renewcommand{\doi}[1]{\url{https://doi.org/#1}}
\let\orcidlogo\relax
\usepackage{xurl,orcidlink}

\newcommand{\Wd}{W_{\mathrm d}}
\newcommand{\Wf}{W_{\mathrm f}}
\newcommand{\Wdb}{\bar W_{\mathrm d}}
\newcommand{\Wfb}{\bar W_{\mathrm f}}
\newcommand{\eW}{e_{\mathrm W}}
\newcommand{\papertitle}{Spectral filtering of amplitude-dependent directions in free-decay model reduction}
\newcommand{\bbeta}{\bm{\beta}}
\newcommand{\bgamma}{\bm{\gamma}}
\newcommand{\bQ}{\bm{Q}}
\newcommand{\bV}{\bm{V}}
\newcommand{\bM}{\bm{M}}
\newcommand{\bK}{\bm{K}}
\newcommand{\bC}{\bm{C}}
\newcommand{\bY}{\bm{Y}}
\newcommand{\bX}{\bm{X}}
\newcommand{\bI}{\bm{I}}
\newcommand{\bS}{\bm{S}}
\newcommand{\bD}{\bm{D}}
\newcommand{\bG}{\bm{G}}

\newcommand{\bR}{\bm{R}}
\newcommand{\bT}{\bm{T}}
\newcommand{\bU}{\bm{U}}
\newcommand{\bZ}{\bm{Z}}
\newcommand{\bLambda}{\bm{\varLambda}}
\newcommand{\bPhi}{\bm{\varPhi}}
\newcommand{\bPsi}{\bm{\varPsi}}
\newcommand{\bSigma}{\bm{\varSigma}}
\newcommand{\bXi}{\bm{\varXi}}
\newcommand{\ba}{\bm{a}}

\newcommand{\be}{\bm{e}}
\newcommand{\bfv}{\bm{f}}
\newcommand{\bq}{\bm{q}}
\newcommand{\bu}{\bm{u}}
\newcommand{\bv}{\bm{v}}

\newcommand{\bpsi}{\bm{\psi}}
\newcommand{\btheta}{\bm{\theta}}

\expandafter\gdef\csname r@S-app:terms\endcsname{{S1}{1}{}{section.1}{}}
\expandafter\gdef\csname r@S-tab:notation\endcsname{{S1}{1}{}{table.1}{}}
\expandafter\gdef\csname r@S-tab:terms\endcsname{{S2}{2}{}{table.2}{}}
\expandafter\gdef\csname r@S-app:leak\endcsname{{S2}{3}{}{section.2}{}}
\expandafter\gdef\csname r@S-eq:orth\endcsname{{S1}{3}{}{equation.1}{}}
\expandafter\gdef\csname r@S-app:sweep\endcsname{{S3}{4}{}{section.3}{}}
\expandafter\gdef\csname r@S-fig:sweep\endcsname{{S1}{5}{}{figure.caption.1}{}}
\expandafter\gdef\csname r@S-fig:nssec\endcsname{{S2}{7}{}{figure.caption.2}{}}
\expandafter\gdef\csname r@S-sec:gcvddetail\endcsname{{S4}{8}{}{section.4}{}}
\expandafter\gdef\csname r@S-tab:settings\endcsname{{S3}{9}{}{table.caption.8}{}}
\expandafter\gdef\csname r@S-tab:settings2\endcsname{{S3}{10}{}{table.caption.10}{}}
\expandafter\gdef\csname r@S-tab:info\endcsname{{S4}{10}{}{table.caption.12}{}}
\expandafter\gdef\csname r@S-sec:canondetail\endcsname{{S4}{10}{}{section*.14}{}}
\expandafter\gdef\csname r@S-sec:globaldetail\endcsname{{S5}{11}{}{section.5}{}}
\expandafter\gdef\csname r@S-sec:ssmdetail\endcsname{{S6}{12}{}{section.6}{}}
\expandafter\gdef\csname r@S-fig:ssm\endcsname{{S3}{13}{}{figure.caption.18}{}}
\expandafter\gdef\csname r@S-sec:limitsdetail\endcsname{{S7}{13}{}{section.7}{}}
\expandafter\gdef\csname r@S-app:contrast\endcsname{{S8}{15}{}{section.8}{}}
\expandafter\gdef\csname r@S-fig:energyshares\endcsname{{S4}{16}{}{figure.caption.26}{}}
\expandafter\gdef\csname r@S-sec:noisedetail\endcsname{{S9}{17}{}{section.9}{}}
\expandafter\gdef\csname r@S-app:noise\endcsname{{S10}{19}{}{section.10}{}}
\expandafter\gdef\csname r@S-fig:noise\endcsname{{S5}{20}{}{figure.caption.40}{}}
\expandafter\gdef\csname r@S-tab:noiserom\endcsname{{S5}{21}{}{table.caption.37}{}}
\expandafter\gdef\csname r@S-tab:noiseclo\endcsname{{S6}{22}{}{table.caption.46}{}}
\expandafter\gdef\csname r@S-sec:reprodetail\endcsname{{S11}{23}{}{section.11}{}}
\expandafter\gdef\csname r@S-fig:noisebasis\endcsname{{S6}{24}{}{figure.caption.50}{}}
\expandafter\gdef\csname r@S-tab:repro\endcsname{{S7}{25}{}{table.caption.52}{}}
\expandafter\gdef\csname r@S-sec:repro\endcsname{{S12}{25}{}{section.12}{}}
\expandafter\gdef\csname r@S-sec:spectrumdetail\endcsname{{S13}{26}{}{section.13}{}}
\expandafter\gdef\csname r@S-tab:subst\endcsname{{S8}{27}{}{table.caption.55}{}}
\expandafter\gdef\csname r@S-sec:rankone\endcsname{{S14}{28}{}{section.14}{}}
\expandafter\gdef\csname r@S-tab:rankone\endcsname{{S9}{29}{}{table.caption.60}{}}
\expandafter\gdef\csname r@S-sec:torusdetail\endcsname{{S15}{29}{}{section.15}{}}
\expandafter\gdef\csname r@S-tab:torus\endcsname{{S10}{30}{}{table.caption.63}{}}
\expandafter\gdef\csname r@S-sec:latticedetail\endcsname{{S16}{31}{}{section.16}{}}
\expandafter\gdef\csname r@S-tab:latdef\endcsname{{S11}{31}{}{table.caption.66}{}}
\expandafter\gdef\csname r@S-fig:torussec\endcsname{{S7}{32}{}{figure.caption.64}{}}
\expandafter\gdef\csname r@S-tab:latticefull\endcsname{{S12}{33}{}{table.caption.69}{}}
\expandafter\gdef\csname r@S-sec:partial\endcsname{{S17}{33}{}{section.17}{}}
\expandafter\gdef\csname r@S-tab:a3\endcsname{{S13}{34}{}{table.caption.73}{}}

\begin{document}

\title{\papertitle}
\author*[1]{\fnm{David} \sur{Chelidze}\,\orcidlink{0000-0003-0655-1439}}\email{chelidze@uri.edu}
\equalcont{These authors contributed equally to this work.}
\author[1]{\fnm{Dalton L.} \sur{Stein}}
\equalcont{These authors contributed equally to this work.}
\affil[1]{Nonlinear Dynamics Laboratory, Department of Mechanical, Industrial and Systems Engineering, University of Rhode Island, Kingston, RI 02881, USA}
\abstract{%
Amplitude-dependent mode shapes need not enrich a linear modal reduction basis. We examine how the linear spectrum controls directions identified from a free decay. For a nonlinear force along one spatial direction, noise-free full-state regression gives complex displacement eigenvectors proportional to the linear resolvent at their fitted poles applied to the force direction, provided the state block has full rank and those poles lie outside the linear spectrum. The classical ratio of coupling to spectral gap is a first-order approximation to this filtering. On the beam with a grounded cubic spring, the identified basis is numerically equivalent to modal truncation. On the mass--spring lattice with a bounded spectrum, exchanging one linear mode for one identified correction at fixed dimension reduces station-displacement error by one to four orders of magnitude below the resonance jump, at one forcing frequency across five releases. Proper orthogonal decomposition (POD) of those decays fails in that comparison. The identified correction nearly coincides with static flexibility, which is more accurate in $24$ of $30$ basis--decay pairs below the jump. The decay supplies the correction without the nonlinear station's location. At dimension six, a tenfold gain at both tested amplitudes survives all $25$ noise realizations at $70$~dB and $8$ of $25$ at $60$~dB; the tested partial-sensing designs lose most of this gain. A directional-containment diagnostic tests the identified corrections without bounding forced-response error. Every modal span balances its period energy in the linear benchmark, so balance alone cannot establish completeness.%
}
\keywords{reduced-order modeling, characteristic value decomposition, proper orthogonal decomposition, nonlinear normal modes, subspace containment, free-decay identification}
\maketitle
\begin{figure*}[t!]
\centering
\textbf{Graphical abstract}\par\smallskip
\includegraphics[width=.95\textwidth]{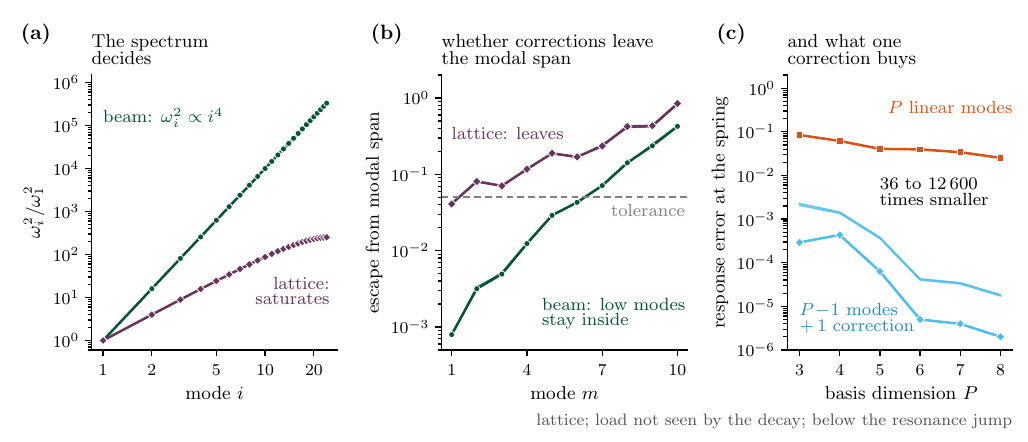}
\end{figure*}

\section{Introduction}\label{sec:intro}

An amplitude-dependent mode shape can rotate substantially while remaining close to a span of low linear modes. Such a rotation need not supply a useful enrichment direction for a projection-based reduced-order model. In a
projection-based reduced-order model (ROM) the displacement is approximated as
$\bu\approx\bQ\ba$, where the $P$ columns of $\bQ$ form the \emph{reduction
basis} and $\ba$ holds the reduced coordinates. The span of a set of linear
normal modes is their \emph{modal span}, and the basis of the $P$ lowest linear
modes is \emph{modal truncation}. Three largely separate literatures choose such
bases: one extracts a subspace from data, one computes invariant objects from a
model, and one identifies amplitude-dependent modal properties from
measurements. This paper asks a question between them---\allowbreak{}when does an
amplitude-dependent direction earn a place in a reduction basis, and how should
the retained dimension be chosen---\allowbreak{}and on the structures examined here
the answer depends on the linear spectrum.

\subsection{Data-driven subspaces and the criterion problem}

Proper orthogonal decomposition (POD), whose proper orthogonal modes (POMs) are
the eigenvectors of the correlation matrix of response snapshots ordered by
captured variance, was introduced for coherent structures in turbulence
\citep{sirovich1987,berkooz1993} and is standard in structural dynamics
\citep{liang2002,han2003,kerschen2005}; for a linear system with
mass-proportional damping its modes converge to the linear normal modes
\citep{feeny2002}. It has been applied to shells \citep{amabili2003} and
microstructures \citep{gobat2022}, underlies projection-plus-interpolation
strategies for parametric problems \citep{amsallem2008,benner2015}, and has
balanced variants that trade variance optimality for input--output fidelity
\citep{willcox2001}. Variance optimality is not dynamical adequacy, and the
difficulty has always been the \emph{criterion}: how many modes should be retained? Smooth
orthogonal decomposition replaces the variance objective and returns linear
normal modes for a broader class of excitation
\citep{chelidze2006,farooq2008}, with a state-variable extension
\citep{feeny2008} and an application to model reduction \citep{ilbeigi2017}.
Closest to the present work, \citet{bhattacharyya2019,bhattacharyya2021}
proposed \emph{energy closure}---\allowbreak{}retain the smallest subspace on which
the energy dissipated over a period balances the energy supplied---\allowbreak{}and
showed on a periodically kicked beam that a variance criterion can fail where
energy closure succeeds; \citet{bhattacharyya2022} replaced the poorly
conditioned imbalance by per-quantity energy-\emph{convergence} tests for
noisy data. A separate thread asks which subspace is \emph{robust} across
operating conditions \citep{chelidze2014,segala2015}, a question taken up in
Section~\ref{sec:transfer}. Dynamic mode decomposition (DMD) and its Koopman
interpretation \citep{schmid2010,rowley2009,mezic2005}, and realization-based
and operational modal methods \citep{juang1985,mohanty2006,stein2023}, instead
fit a linear operator and return modes with frequencies and growth rates
attached, the property relied on here. Refitted window by window, as in the
windowed and online DMD of time-varying systems \citep{zhang2019}, such an
operator tracks drifting eigenvalues, and on a free decay it would trace the same
amplitude-dependent poles as the decomposition used here.

\subsection{Model-based invariant objects}

Where a model is available, the nonlinear analog of a modal subspace is an
invariant manifold. A nonlinear normal mode (NNM) is used here in the sense of
\citet{shaw1991}: the two-dimensional invariant manifold in state space that
continues one linear eigenspace to finite amplitude; for the damped structures
studied here its motions decay, and no periodic-orbit convention is used. Its
backbone is the curve of free-vibration frequency against amplitude. ``Mode''
without qualification means a linear normal mode; a \emph{characteristic mode} is
a state-space eigenvector of one analysis window; its displacement part may require realification before it is used in a real reduction basis (Section~\ref{sec:gcvd}). The
computational and experimental machinery built on NNMs
\citep{kerschen2009,peeters2009,peeters2011jsv,renson2016,nasir2022} gives
amplitude-dependent backbones and the interactions a linear basis cannot
represent. A spectral submanifold (SSM) is the smoothest invariant manifold
tangent at equilibrium to a spectral subspace, the span of a chosen set of
linear modes of the damped system. Its existence and uniqueness require appropriate smoothness and spectral assumptions, including external non-resonance conditions through an order determined by the spectral quotient \citep{haller2016,llave2019}, and has been
developed into explicit reduced dynamics for structures \citep{jain2018}, with
extensions to internal resonance and forced response \citep{li2022,li2024}, to
fractional and mixed-mode manifolds \citep{haller2023}, and to data via delay
embedding \citep{axas2023,cenedese2022}.

An SSM reduction uses a nonlinear \emph{parameterization} of an invariant manifold associated with a selected spectral subspace. The exact manifold supports invariant reduced dynamics; a finite-order parameterization approximates it, with accuracy depending on the expansion order and the relevant non-resonance conditions. What we build is a flat
subspace chosen so that the sampled responses lie close to it, an
\emph{approximate embedding}; the ROM is its Galerkin projection---\allowbreak{}the full
equations of motion, nonlinear forces included, evaluated at $\bu=\bQ\ba$
and premultiplied by $\bQ^{\mathsf{T}}$---\allowbreak{}so it involves no expansion and no
spectral condition, and pays in dimension and in invariance
(Section~\ref{sec:ssm}). How far the sampled response leaves the subspace is
then a single computable geometric quantity, which is not a bound on the error
of the forced response (Section~\ref{sec:limits}). The geometrically nonlinear
structural-dynamics community enriches a modal span rather than replacing it:
modal derivatives and quadratic manifolds \citep{jain2017,rutzmoser2017,guo2026} (a
modal derivative is the derivative of a mode shape with respect to a modal
amplitude), implicit condensation and expansion \citep{hollkamp2008},
non-intrusive and normal-form constructions
\citep{mignolet2013,vizzaccaro2020,vizzaccaro2021}, reviewed in
\citet{touze2021}, and operator inference for the reduced operators themselves
\citep{peherstorfer2016}. They ask our question---\allowbreak{}which directions beyond a
set of linear modes does the nonlinearity require?---\allowbreak{}and answer it from the
model. We ask whether a free decay identifies directions required beyond a retained linear modal span, and when that span already contains the identified amplitude dependence.

\subsection{Amplitude-dependent modes from data, and the gap this paper fills}

Characteristic value decomposition and its generalized variant (GCVD)
\citep{li2025,stein2025} fit, on each window of a record (a segment
over which the response is treated as linear), the linear relation between the
state and its time derivative, the continuous-time counterpart of exact DMD
\citep{tu2014} applied to displacement and velocity snapshots, and return its
eigenvalues (characteristic values: the poles at that window's amplitude) and
eigenvectors (characteristic modes). Sweeping windows down a free decay traces
how frequency, damping and shape change as the energy decays, as windowed DMD
would. The line of work followed here uses the tracked shapes themselves as a
reduction basis, through robustness matrices (Section~\ref{sec:gcvd}); what
this paper adds is the question of when that basis needs directions beyond the
linear modes. Linear time-domain identification of free decays recorded at several response levels was used early for the same purpose: the identified quasi-linear frequencies, damping factors and mode shapes change with amplitude, and an oversized model absorbs the harmonics as additional modes \citep{ibrahim1984}. Other decompositions reach the same dependence: a
window-wise smooth orthogonal decomposition, or the wavelet power-spectral
decomposition of \citet{taslicay2026}, which obtains instantaneous frequencies
and shapes of closely spaced nonlinear modes from a ring-down; which
decomposition feeds the construction is not varied here. \citet{stein2025}
stack one tracked mode's characteristic shapes across windows into a
\emph{resonance robustness matrix} $\bS_m$, whose singular vectors span a linear
embedding of the nonlinear geometry at that resonance, trained on a free decay
as the richest low-cost data set. That method is the starting point, not a
contribution of this paper; it is related to the robust subspaces of
\citet{chelidze2014} and \citet{segala2015}, and complementary to control-based
and phase-locked continuation, which hold a test structure on a chosen periodic
response by feedback and measure amplitude dependence directly
\citep{barton2012,barton2017,raze2025}.

\paragraph{Terms and notation} A \emph{release} is the initial state from which one free decay starts. The nonlinear element of each structure is a grounded cubic spring at one point, the \emph{station}; at a given amplitude it changes the tangent stiffness by the rank-one \emph{tangent-stiffness perturbation} $\Delta\bK=3k_3\langle w_{\mathrm a}^2\rangle\bpsi\bpsi^{\mathsf{T}}$, with $\bpsi$ its direction in modal coordinates (the \emph{attachment vector}) and $w_{\mathrm a}=\bpsi\cdot\ba$ its displacement, and the \emph{spectral gap} between modes $m$ and $i$ is the difference $\omega_m^2-\omega_i^2$ of their squared natural frequencies (Eq.~\eqref{eq:pert}). The \emph{correction} of mode $m$ is the leading direction of its family of identified shapes after its \emph{near-linear shape}, its shape in the lowest-amplitude window, has been removed (Eq.~\eqref{eq:deflate}); its \emph{escape} is the norm of its part outside a retained span (Eq.~\eqref{eq:escape}), and the span \emph{contains} the corrections when every escape is below a tolerance. An enriched basis of dimension $P$ holds $P-1$ near-linear shapes and one correction, and its \emph{gain} is the error of modal truncation of the same dimension divided by its own error. The \emph{static-flexibility direction} $\btheta=\bK^{-1}\bpsi$ is the static deflection under a unit force at the station. A \emph{resonance jump} is the forcing amplitude at which the hardening forced response of the lattice leaves its lower branch for the upper one. Noise levels are signal-to-noise ratios of the records in decibels, and $\eW$ is the normalized energy imbalance of Eq.~\eqref{eq:eW}. The remaining terms and notation are collected in Supplementary Section~\ref{S-app:terms}.

What the construction does not settle is when those directions are worth their
place. \citet{stein2025} found two significant directions per resonance on a
three-mass chain, and no clear cutoff on a von K\'arm\'an beam (whose mid-plane
stretching couples bending to axial motion), where an eight-dimensional basis
was retained. Section~\ref{sec:model} reproduces the published benchmark of
\citet{bhattacharyya2021}, whose closed-form steady state makes every quantity
exact, and Section~\ref{sec:routes} sets out the two routes compared.
Section~\ref{sec:freeid} identifies the attached beam from a single decay.
Section~\ref{sec:select} shows that a robustness family fixes a subspace but not a
useful ordering, and proposes deflation and a directional-containment diagnostic,
not an error bound, that tests whether a candidate subspace contains the identified corrections.
Section~\ref{sec:spectrum} identifies the ratio of the tangent-stiffness
perturbation to the spectral gap, not the form of the nonlinearity, as what
governs, to first order, whether the corrections leave the low modal span, and shows that for a nonlinearity at one point the identified shapes obey the exact form of that spectral filter; this accounts for the
chain of \citet{stein2025}, and their beam is consistent with the slow--fast
mechanism established for von K\'arm\'an beams \citep{jain2018}.
Section~\ref{sec:lattice} carries the construction through on a lattice, the
structural class of phononic and metamaterial devices \citep{hussein2014}, where
the corrections do add. Section~\ref{sec:transfer} quantifies the load
independence that justifies a free decay at all, Section~\ref{sec:noise} the effect
of noise on each stage of the procedure, and Section~\ref{sec:ssm} the cost of a
flat subspace against an invariant-manifold parameterization. \ref{sec:eW} shows
that the imbalance criterion vanishes identically on a modal span, so zero
imbalance cannot establish completeness.

This is a numerical mechanism study, fully observed except in the partial-sensing test of Section~\ref{sec:transfer}. Except in
Section~\ref{sec:noise} and that test (sensor records mapped onto modal coordinates by a modal filter, one run with noise), every record is the noise-free modal displacement,
velocity and acceleration of a simulated structure. The basis extraction uses no
nonlinear coefficient and no load, but the release design, the labeling of the
beam's quiet end and the final Galerkin model use model information;
Supplementary Table~\ref{S-tab:info} states what each stage uses and Supplementary Table~\ref{S-tab:settings}
the identification settings.

\section{Two structures and the benchmark}\label{sec:model}

\subsection{Model}

\begin{figure*}[tp]
\centering
\includegraphics[width=\linewidth]{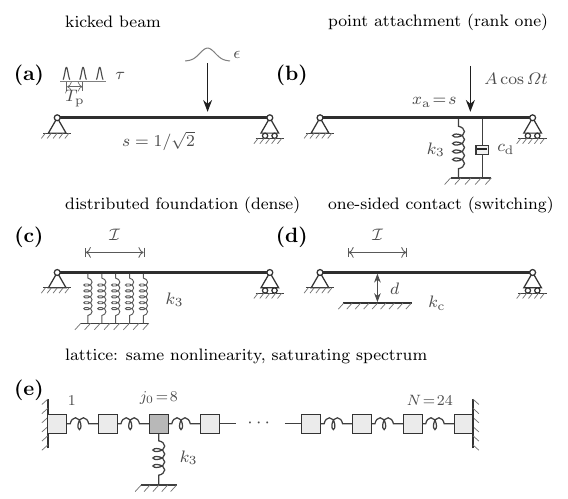}
\caption{The five systems. (a)~The benchmark of \citet{bhattacharyya2021}, Eq.~\eqref{eq:pde}: a
simply supported Euler--Bernoulli beam with Rayleigh damping, axially unrestrained so that mid-plane
stretching is absent and the only nonlinearity is the attached element, kicked periodically by a localized
load. (b)~A grounded cubic spring and dashpot at the load station, Eq.~\eqref{eq:attached}, a rank-one
tangent perturbation. (c)~A cubic elastic foundation distributed over an interval $\mathcal{I}$, a dense
perturbation. (d)~A stiff one-sided contact over the same interval. (e)~A fixed--fixed mass--spring
lattice carrying a rank-one nonlinearity of the same form as (b) at one mass. Panels (a)--(d) share one
structure and differ in nonlinearity; (b) and (e) share the form of the nonlinearity and differ mainly in
spectrum (Section~\ref{sec:spectrum}).}
\label{fig:systems}
\end{figure*}

We use the model of \citet{bhattacharyya2021} without modification (Fig.~\ref{fig:systems}a). A uniform,
simply supported Euler--Bernoulli beam with Rayleigh damping, in
nondimensional form on $0\le x\le 1$, obeys
\begin{equation}
w'''' + c_{\mathrm v}\,\dot w + c_{\mathrm m}\,\dot w'''' + \ddot w
  = f(x;\epsilon,s)\,g(t;\tau,T_{\mathrm p}),
\label{eq:pde}
\end{equation}
with $w(0,t)=w(1,t)=w''(0,t)=w''(1,t)=0$. Primes denote $\partial/\partial x$
and dots $\partial/\partial t$; $c_{\mathrm v}$ is the viscous (mass-proportional)
damping coefficient and $c_{\mathrm m}$ the strain-rate (stiffness-proportional) one.
The load is a unit impulse localized in space about $x=s$ over a width
$\epsilon$ and in time about $t=T_{\mathrm p}/2$ over a width $\tau$, repeated with period
$T_{\mathrm p}$; both factors are raised-cosine pulses normalized to unit integral, so
$\epsilon$ and $\tau$ control the spatial and temporal impulsivity without
changing the total impulse per period.

Expanding in the mass-normalized normal modes $\phi_i(x)=\sqrt2\sin(i\pi x)$,
with natural frequencies $\omega_i=(i\pi)^2$ and modal damping
$c_i=c_{\mathrm v}+c_{\mathrm m}\omega_i^2$, gives the decoupled modal equations
\begin{equation}
\begin{gathered}
\ddot a_i + c_i\dot a_i + \omega_i^2 a_i = f_i\,g(t;\tau,T_{\mathrm p}),
\\
f_i=\int_0^1 f(x;\epsilon,s)\,\phi_i(x)\,\mathrm{d}x .
\end{gathered}
\label{eq:modal}
\end{equation}
Throughout we use $T_{\mathrm p}=1/2\pi$, $\tau=10^{-3}$, $\epsilon=2\times10^{-3}$,
$s=1/\sqrt2$, and retain $N=100$ modes with $J=90$ Fourier terms in $g$, as in
\citet{bhattacharyya2021}; we call this the reproduction setting. Three damping cases are considered: \emph{viscous}
($c_{\mathrm v}=1$, $c_{\mathrm m}=0$), \emph{material} ($c_{\mathrm v}=0$, $c_{\mathrm m}=10^{-2}$), and
\emph{Rayleigh} ($c_{\mathrm v}=1$, $c_{\mathrm m}=10^{-3}$).

\subsection{Closed-form steady state}

Because the steady state is periodic with the forcing period, every quantity
needed below is available as a truncated Fourier series in closed form. Writing
$g(t)=T_{\mathrm p}^{-1}+\sum_\ell d_\ell\cos(\ell\omega t)$ with $\omega=2\pi/T_{\mathrm p}$, the steady-state
modal amplitude is
\begin{multline}
a_i(t)=\frac{f_i}{\omega_i^2 T_{\mathrm p}}
  +\sum_{\ell=1}^{J}\frac{d_\ell f_i}{(\ell c_i\omega)^2+\alpha_{i\ell}^2}
\\ {}\times\bigl[\alpha_{i\ell}\cos(\ell\omega t)+\ell c_i\omega\sin(\ell\omega t)\bigr],
\\ \alpha_{i\ell}=\omega_i^2-(\ell\omega)^2 .
\label{eq:steady}   
\end{multline}
All correlation matrices, energies and ROM responses reported here are evaluated
analytically from these coefficients rather than by quadrature, so the approximations in the comparison are
the truncation to $N$ modes and the truncation of the temporal Fourier series to $J$ terms. We verified
$f_i$ and $d_\ell$ against direct numerical quadrature (agreement to eight
significant figures, including at the removable singularities $i\epsilon=2$ and
$T_{\mathrm p}=\ell\tau$), and the full-system energy balance closes to
$|\Wd/\Wf-1|=3.3\times10^{-16}$ 
(at most $3.6\times10^{-15}$ for every $J$ and $N$ tried, so the balance is not a test of either truncation)%
.

A structural feature of this parameter set drives the POD and
energy-criterion results of Sections~\ref{sec:model} and~\ref{sec:eW}.
Since $\omega_i=(i\pi)^2$ and $\omega=2\pi/T_{\mathrm p}=4\pi^2$, the condition
$\omega_i=\ell\omega$ reads $i=2\sqrt{\ell}$: the modes $2,4,6,\dots$ are in
\emph{exact} resonance with the forcing harmonics $1,4,9,\dots$ up to the highest harmonic retained. 
With $J=90$ the harmonics reach $81$, so $9$ modes ($2$--$18$) are in exact resonance, and mode~$20$ needs $J\ge100$.
The set does not stop at $20$: it holds $28$ even modes through $56$ at $J=800$ and all $50$ even modes of the $N=100$ truncation for $J\ge2500$.%

At resonance
the response is damping-limited, $|a_i|\simeq d_\ell f_i/(\ell c_i\omega)$, so with
$c_i=c_{\mathrm v}$ constant the displacement amplitude scales as $f_i/\omega_i\propto
i^{-2}$ while the velocity amplitude $\ell\omega|a_i|\propto f_i$ is nearly flat in
$i$. 
Nine modes therefore carry comparable energy flux at $J=90$ ($99.7\,\%$ of the viscous dissipation) while two carry almost all the displacement variance; at the converged
truncation the even modes $2$--$20$ carry $86.5\,\%$ and the modes above $20$ carry $13.2\,\%$.%

\subsection{Verification against the published results}

The truncation of the temporal series matters. The dissipated energy at $J=90$ is $15.3\,\%$ (viscous), $8.0\,\%$ (material) and
$4.7\,\%$ (Rayleigh) below its value at larger $J$. We call $J=800$ the converged benchmark: from $J=800$ to $J=10^{4}$ the dissipated energy at $N=100$ changes by
$7.5\times10^{-7}$ (relative), and $N=150$ and $200$ change it by at most $2.1\times10^{-4}$.
Supplementary Table~\ref{S-tab:repro} gives the reproduction ($J=90$) and the converged benchmark ($J=800$) side by side.%

Supplementary Table~\ref{S-tab:repro} reproduces the two published comparisons at the reproduction setting. Variance-based
selection at the $99.9\,\%$ level and the resulting ROM errors agree closely with
\citet{bhattacharyya2021} for the viscous case; the energy-closure selection
reproduces their order of magnitude, 
but only at $J=90$: at $J=800$ the viscous energy-closure row has errors $450$ and $634$ times larger at the published $P=20$, and the energy-closure rule itself selects $P=2$ there, against $P=22$ at $J=90$%
. The viscous variance row agrees to within
$2\,\%$ of the published errors. The other rows agree in order of magnitude
only (factors of 
$1.3$ to $8.2$%
), and for the material case our variance
criterion selects $P=2$. One candidate cause is the correlation-matrix definition (the uncentered second-moment matrix we
use reproduces their $P=6$); the other, their unstated $\eW$ tolerance, is analyzed with the reproduction table in Supplementary Section~\ref{S-sec:reprodetail}.

\section{The two routes}\label{sec:routes}

\subsection{POD with variance and energy criteria}

POD of the displacement ensemble returns modes that are variance-optimal by
construction, ordered by their eigenvalues. A variance criterion retains enough
to capture a stated fraction of the ensemble variance. The energy criteria of
\citet{bhattacharyya2021,bhattacharyya2022} act instead on the period energy
budget: with $\bQ$ an $N\times P$ orthonormal basis and $\bG=\bQ\bQ^{\mathsf{T}}$
the projector, the dissipated and input energies restricted to the subspace
(those of the projected full-model response $\bG\ba(t)$, not of a separately
integrated reduced model) are
$\Wdb(P)$ and $\Wfb(P)$, and the normalized imbalance
\begin{equation}
\eW(P)=\frac{|\Wdb(P)-\Wfb(P)|}{\Wd}
\label{eq:eW}
\end{equation}
is required to fall below a tolerance (energy \emph{closure}), or each energy
is required to have converged in $P$ (energy \emph{convergence}).

\subsection{GCVD of a free decay and the resonance robustness matrix}
\label{sec:gcvd}

GCVD operates on a window of response data arranged as the two state blocks
$\bX_1=[\,\bY\ \ \dot{\bY}\,]$ and $\bX_2=[\,\dot{\bY}\ \ \ddot{\bY}\,]$, where
$\bY$ collects snapshots of the recorded coordinates. For an unforced linear
system the blocks are related by the state matrix and the decomposition returns
the characteristic values and modes realizing that relation
\citep{li2025,stein2025}. 
Every identified pair with a non-negligible displacement part is
retained at this stage. The decomposition factors the two blocks as
$\bX_1=\bXi\bSigma_1\bV^{\mathsf{H}}$ and
$\bX_2=\bXi\bSigma_2\bV^{\mathsf{H}}$, with a common temporal basis
$\bXi$ and the characteristic modes, in state space, as the columns of $\bV$.
Following \citet{stein2025}, $\bV$ is the eigenvector matrix of the
\emph{balanced} matrix
$\tfrac14\big(\bR_{21}\bR_{11}^{-1}+\bR_{22}\bR_{12}^{-1}+\bR_{11}\bR_{21}^{-1}+\bR_{12}\bR_{22}^{-1}\big)$,
$\bR_{ij}=\bX_i^{\mathsf{H}}\bX_j$, formed from the blocks; the
normalization $\bSigma_1=\bI$ then gives $\bXi=\bX_1\bV^{-\mathsf{H}}$. The beam's state data, whose frequencies span decades, are whitened by their own singular value decomposition before solving and mapped back afterward; because the whitening keeps every direction of the state data in every window here, it is an invertible change of coordinates and leaves the identified quantities unchanged (a whitening that discarded directions would not); the lattice's are used unwhitened (Supplementary Section~\ref{S-sec:gcvddetail}). It is useful to state the decomposition with the characteristic values
displayed. Diagonalizing $\bSigma_2=\bT\bLambda\bT^{-1}$ and rotating the
pair, $\bU=\bXi\bT$ and $\bPhi=\bV\bT^{-\mathsf{H}}$, gives
\begin{equation}
\begin{gathered}
\bX_1=\bU\bPhi^{\mathsf{H}},\qquad
\bX_2=\bU\bLambda\bPhi^{\mathsf{H}}+\bZ,\\
\bLambda=\operatorname{diag}(\lambda_i),
\end{gathered}
\label{eq:diagform}
\end{equation}
in which the first relation is exact by construction and every departure from a
one-pole-per-coordinate description is carried by $\bZ$. The rotation leaves the
poles unchanged and changes the shape set from the columns of $\bV$ to those
of $\bPhi$, the \emph{regression shapes}, which we report throughout (Section~\ref{sec:canon}); $\bZ$ is the natural residual
of the identification. The
superscript $\mathsf{H}$ denotes the conjugate transpose, $-\mathsf{H}$ the inverse
of the conjugate transpose and $+$ the Moore--Penrose pseudo-inverse.

Equivalently, and without reference to the balanced matrix,
Eq.~\eqref{eq:diagform} is the eigendecomposition of the least-squares
state-rate operator $\bX_1^{+}\bX_2$: its eigenvalues are the characteristic
values, and the regression shapes are the biorthogonal duals of its
eigenvectors. The balanced matrix therefore fixes the normalization of the
columns and the conditioning of the intermediate steps, not the identified
quantities. The statement
holds for a state block of full column rank and an invertible eigenvector matrix, as used here; the whitening noted above
improves its conditioning when the spectrum spans decades. This operator form is the definition
implemented in version 1.1.1 of the open-source NCVD toolbox~\citep{chelidze2026ncvd}, an
implementation independent of the archived code that produced the results here, and the one we recommend for
new work; the results here use the balanced construction of \citet{stein2025}.

The complex eigenvectors must be distinguished from the real shapes used in the reduction basis. Write $A_{\mathrm{row}}=\bX_1^{+}\bX_2$. For real state data, Eq.~\eqref{eq:diagform} gives $A_{\mathrm{row}}=\bPhi^{-\mathsf{H}}\bLambda\bPhi^{\mathsf{H}}$, so the right eigenvector of the column-state operator $A_{\mathrm{row}}^{\mathsf{T}}$ at $\lambda_i$ is $\overline{\bPhi}_{:,i}$. Its first $n$ entries form the complex displacement eigenvector $\bv_i$; the state stacks $n$ displacements above $n$ velocities. Equivalently, $\bPhi_{:,i}$ is paired with $\overline{\lambda_i}$ as a column-state eigenvector. A classically damped linear reference admits displacement eigenvectors that are real up to phase; the fitted nonlinear operator need not. The basis uses the structure-specific realification procedures of Supplementary Table~\ref{S-tab:settings}: the beam aligns the principal axis of the centered spatial real--imaginary scatter, whereas the lattice uses the half-angle of the sum of the squared complex components. The real part is then retained and normalized. Conjugation leaves either resulting real direction unchanged up to sign. We record the modal phase collinearity (MPC), which equals one for a vector that is real up to phase; no pole is rejected on MPC. The exact complex resolvent identity in Section~\ref{sec:coincide} concerns $\bv_i$ before realification. Its numerical checks also compare realified shapes with identically realified resolvent directions.

Following \citet{stein2025} we apply the decomposition to a free ring-down with
the excitation identically zero, sweep windows down the decay, and assemble for
each tracked mode a resonance robustness matrix $\bS_m$ whose columns are that
mode's characteristic shape at each amplitude (a run of windows in which the track follows another mode's pole is left out;
Supplementary Section~\ref{S-sec:gcvddetail}). Four implementation choices
follow, one from the algebra and three from the physics.

\paragraph{Characteristic values are eigenvalues} The poles are read as the eigenvalues of
$\bSigma_2=\bXi^{+}\bX_2\bV^{-\mathsf{H}}$, as in the NCVD toolbox, and not as its diagonal entries:
$\bSigma_2$ is diagonal only for an exactly linear, noise-free record, and on a nonlinear decay its
off-diagonal entries are small against $|\lambda|$ but of the order of $\mathrm{Re}\,\lambda$, which is the
damping, so reading the diagonal corrupts the decay rates first and, at the top of a strongly nonlinear
decay, the frequencies as well. The shapes are the regression shapes $\bPhi$ of
Eq.~\eqref{eq:diagform}: the eigenvalue ordering fixes the pairing through the inverse eigenvector transformation and the conjugation convention above, so no additional pole-to-shape assignment is needed. The shapes do not depend on the pole
readout, so no basis built from them below depends on it either. Supplementary
Section~\ref{S-sec:gcvddetail} quantifies both choices against the alternatives, the diagonal readout and
the balanced-matrix shapes $\bV$.

\paragraph{Pairing by conjugacy} A classically damped mode contributes two
poles sharing the same displacement shape: complex conjugates when underdamped, both real
when overdamped. For either pair $\lambda_1\lambda_2=\omega_i^2$ and
$\lambda_1+\lambda_2=-c_i$, so frequency and damping follow without assuming
the mode oscillates, and the overdamped high modes of the strain-rate-damped beam are kept, which a routine accepting only complex-conjugate pairs would discard.

\paragraph{Logarithmic windows, tracked from the quiet end} A hardening attachment (one whose stiffness, and so frequency, increases with
amplitude) shortens the tracked period by a large factor at the top of the
decay, so equal windows either starve the near-linear tail or waste the
high-amplitude end. The window edges are spaced geometrically in time; because
the log amplitude of an exponentially decaying envelope is linear in time, this
spacing is not geometric in amplitude.
On the beam, modes are tracked from the low-amplitude end by shape
continuity, because nearest-frequency labeling would fail if a stiffened low
mode passed a higher mode's linear frequency; shape continuity does not depend
on that. On the lattice no tracking across windows is done: the ten lowest poles of each window by frequency are taken as the
ten tracked modes, in frequency order, and on the clean records every tracked column keeps a modal assurance criterion $\mathrm{MAC}\ge0.82$ with its
shape in the lowest-amplitude window, so that order is the order of the modes.%

\paragraph{Validation against the response, not a spectrum} Every identified
pole is compared with the dominant frequency of the response \emph{projected on
that pole's own identified shape}; a pole whose frequency differs from it by more
than $10\,\%$ fails this \emph{frequency gate}. Projecting first matters: a gate applied to the raw recorded signal would be dominated by whichever
high mode has the fastest sign changes. How that frequency is evaluated on each structure, and when the gate cannot be evaluated, is given in Supplementary Table~\ref{S-tab:settings}.

\paragraph{Releases with equal energy in the band of interest} The question
asked here concerns the modes of the band of interest, which on both structures
are linear modes $1$--$10$: the ten modes that are tracked and from which every
basis below is built. Every free decay identified in this paper therefore
starts from an \emph{in-band} release, one that gives each of those modes the same quadratic
(linearized) modal energy $e$, which excludes the potential stored in the cubic
spring, and leaves the modes above them at rest (on both structures the
nonlinear simulations retain $N=24$ modes),
\begin{equation}
\begin{gathered}
i=1,\dots,10:\quad
a_i(0)=\frac{\sqrt{2e}}{\omega_i}\cos\varphi_i,\\
\dot a_i(0)=-\sqrt{2e}\,\sin\varphi_i,\\
i=11,\dots,24:\quad a_i(0)=0,\quad \dot a_i(0)=0,
\end{gathered}
\label{eq:release}
\end{equation}
so that $\tfrac12(\dot a_i^2+\omega_i^2a_i^2)=e$ for every mode in the band,
$a_i$ being the modal coordinate of Eq.~\eqref{eq:modal}. The phases
$\varphi_i$ are drawn independently and uniformly on $[0,2\pi)$, and one draw of
phases defines one release 
(the generator is NumPy's \texttt{default\_rng}, seeded with $20261003$ plus the index of the draw)%
. The scalar $e$ is calibrated for each release on
the stiffening it produces rather than on a station amplitude, for the reason
given in Section~\ref{sec:contrast}. On the attached beam $e$ is set so that
the mode-1 frequency in the second analysis window matches $24.04$~rad/unit time to
within $0.01\,\%$; on the lattice, so that the mode-1 stiffening in the first analysis window
is
$34.1\,\%$%
, to a relative tolerance of 
$0.2\,\%$ of the stiffening%
. Both
targets are the values of the \emph{concentrated} releases of
Supplementary Section~\ref{S-app:contrast}, which put their energy at the station instead of into the band, so the two designs are compared at matched nonlinear
engagement. We use five releases on the lattice and three on the beam, and
quote every result that depends on the record as the range over them. One beam
release (draw~2) is a degraded identification; it is reported and flagged, not
dropped.

The reason for the design is that a release concentrated at one station does
not test the band modes: on the lattice it puts almost all of the analyzed energy into modes~23
and~24 (Section~\ref{sec:contrast}). Energy does not stay in the band during
an in-band decay either: through the nonlinear coupling the lattice releases
carry 
$31$--$54\,\%$
 of their quadratic modal energy above mode~10 in the first analysis
window. On the beam that share is 
$0.3$--$3.7\,\%$%
. The cubic spring's own potential is not part of that energy; in these windows it is at most 
$6.3\,\%$ of the total on the beam and $1.3\,\%$ on the lattice%
.

On a \emph{linear} decay the construction is vacuous---\allowbreak{}every mode's
robustness matrix is rank one to machine precision, second singular value
$\sim\!10^{-14}$, because the shape does not depend on amplitude. Rank one
therefore diagnoses a shape that does not change with amplitude, not a linear
response: the second mode of the nonlinear three-mass chain of
\citet{stein2025}, in which the middle mass, the only one attached to the cubic
spring, stays at rest, gives a rank-one robustness matrix, and so would any
similar nonlinear normal mode in the sense of \citet{rosenberg1962}, whose modal
line is straight, whatever the amplitude dependence of its frequency. The
construction requires a nonlinearity strong enough to rotate the mode shapes,
not merely to shift the frequencies.

\subsection{The shape convention}\label{sec:canon}
The identities above hold only for the regression shapes $\bPhi=\bV\bT^{-\mathsf{H}}$: the
balanced-matrix shapes $\bV$ satisfy $\bX_1=\bU\bPhi^{\mathsf{H}}$ but not
$\bX_2=\bU\bLambda\bPhi^{\mathsf{H}}$. The consequence of the convention is reproducibility. Computed from
$\bV$, the accuracy table of Section~\ref{sec:select} depends on the BLAS backend; computed from $\bPhi$,
the same quantities agree across two backends to
a relative spread of $9\times10^{-9}$, with the ranking unanimous over every draw on both%
. The residuals of the two identities, the spread under $\bV$, the number of retained pairs and the
effect of the convention under noise are in Supplementary Section~\ref{S-sec:canondetail}.

\paragraph{Software assistance} Generative-AI tools were part of the method of this study. Claude (Anthropic) was used to assist in writing and debuging the analysis, verification and figure code and to design and run the numerical experiments, and OpenAI Codex to review the manuscript, inspect code and perform numerical checks; the models and access routes are those listed in the declaration on generative AI at the end of this manuscript. The principal numerical results were regenerated, and the printed values checked, by the verification script described in the data and code availability statement. The authors verified the implementations against the governing equations stated above.

\section{Identification from a single decay}\label{sec:freeid}

We use the benchmark beam with a grounded cubic spring and a dashpot at the
load station (Fig.~\ref{fig:systems}b),
\begin{equation}
\begin{aligned}
&\ddot a_i + c_i\dot a_i + \omega_i^2 a_i
 \\ {}&+ \psi_i\big[k_3(\bpsi\!\cdot\!\ba)^3 + c_{\mathrm d}(\bpsi\!\cdot\!\dot{\ba})\big]
 = \psi_i A\cos\varOmega t ,
\end{aligned}
\label{eq:attached}
\end{equation}
with $\bpsi$ the attachment direction in modal coordinates. Throughout the
nonlinear sections we retain $N=24$ modes and set $k_3=3000$ and $c_{\mathrm d}=1$, with
the attachment at the load station $x_{\mathrm a}=s=1/\sqrt2$. The identification records
are the three in-band releases of Eq.~\eqref{eq:release}, with $e=356$, $50$
and $753$ for draws~0, 1 and~2, each integrated over $8$ time units and cut
into 10 windows logarithmic in time. The dashpot makes
the damping non-proportional, so reference poles come from the quadratic
eigenvalue problem $\det(\lambda^2\bM+\lambda\bC+\bK)=0$ with the full damping matrix rather than from
modal damping ratios. The attachment is located at the load station, not midspan: midspan is a node of every even mode while the
resonant modes of this load are all even, and an attachment there would reach a
negligible share of the energy.

\begin{figure*}[tp]
\centering
\includegraphics[width=\linewidth]{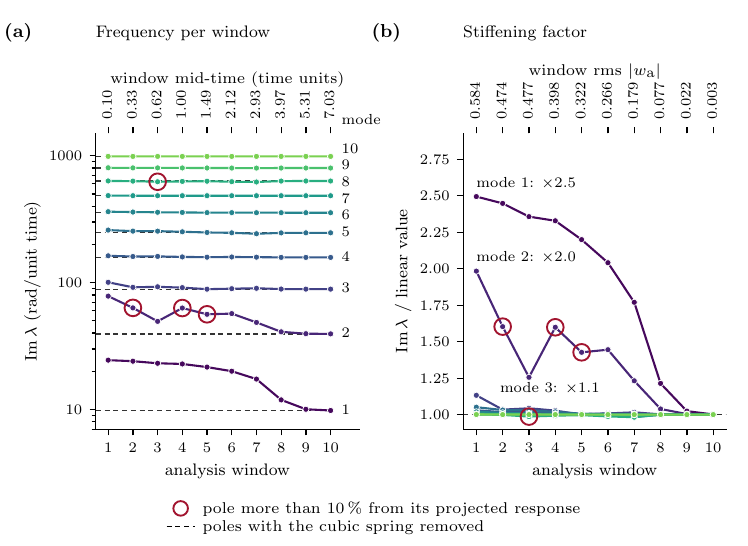}
\caption{Imaginary part of the characteristic values over one in-band release
(draw~0), ten modes. Window~1 is first in time and highest in amplitude;
window~10 is the nearly linear tail. (b)~normalizes by each mode's linear value
so the stiffening factor is comparable across two decades of frequency. Circles
mark pairs failing their own frequency gate; the figure gates all ten modes,
whereas the counts in the text are over the six lowest: %
over all ten, $4$ of the $96$ pairs whose gate can be evaluated fail it
($4$--$13$ over the releases)%
. The top axes give each
window's mid-time in (a) and its rms attachment displacement in (b). Draw~0 is the median-energy release. %
Modes~$7$--$10$ stay within $0.95$--$1.03$ of their linear values in every release.%
}
\label{fig:tracking}
\end{figure*}

Each release, forcing switched off, sweeps 
$2.0$--$2.6$
 decades of window-rms
attachment displacement. Every tracked mode stiffens (Fig.~\ref{fig:tracking}):
the first from its linear $9.813$ to 
$24.48$--$25.67$
 in the top window, with
the stiffening factor falling off sharply with mode index and
\emph{non-monotonically}---\allowbreak{}in every release mode~5 stiffens more than
mode~4, because the perturbation enters each mode as $\psi_i^2$ and follows the
mode shape at the attachment station, not the mode order.

\begin{figure*}[tp]
\centering
\includegraphics[width=\linewidth]{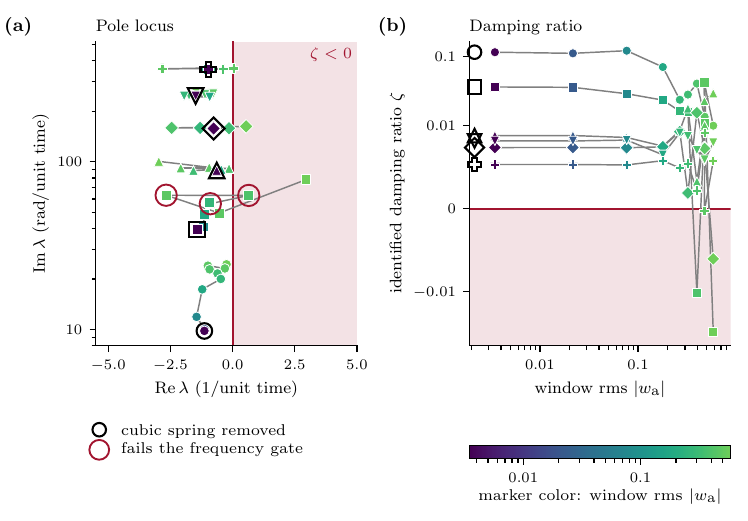}
\caption{Characteristic values from one in-band release (draw~0), swept by
decay amplitude, against the poles of the same structure with the cubic spring
removed (quadratic eigenvalue problem, dashpot included). Open circles mark
pairs failing their own frequency gate; the shaded region is the right half
plane, %
where $4$ of the $60$ pairs of this release fall ($4$--$6$ over the three
releases); $3$ of those $4$ pass their frequency gate, so the frequency can pass its gate where
the damping has failed.
 The frequency axis is logarithmic so all
six modes fit one plane, which straightens loci that are in fact curved.}
\label{fig:poles}
\end{figure*}

The low-amplitude identification approaches the linear reference, whereas parts of the higher-amplitude record remain unreliable. These discrepancies limit the interpretation of the identified quantities. At the
lowest-amplitude window all ten frequencies match the poles of the same
structure with the cubic spring removed to a median of
$2.8\times10^{-5}$--$5.1\times10^{-4}\,\%$%
, worst 
$0.020$--$0.20\,\%$%
, so the track
is anchored correctly. %
Over the six lowest modes, $3$, $4$ and $8$ of the
$56$, $57$ and $58$ pairs whose gate can be evaluated lie more than $10\,\%$ from
the frequency of the response projected on their own shape. They are not
confined to the top of the decay; $4$ of those in the degraded release are mis-tracked windows, left out of $\bS_m$, and $3$ in
the near-linear tail are false alarms of the zero-crossing estimate (Supplementary
Section~\ref{S-sec:limitsdetail}). The mode-1 gate cannot be evaluated in the top two or three
windows, which hold fewer than three zero crossings at $24$--$26$~rad/unit time. And
$4$ to $6$ of the sixty pairs have \emph{negative} identified damping---\allowbreak{}poles in the right half plane for a demonstrably decaying record
 (Fig.~\ref{fig:poles}).

The two halves of a pole can thus fail separately: $13$ of the $15$ right-half-plane pairs of the three releases
pass their frequency gate%
, a consistency check on the frequency that does not certify the shape, while the
decay-rate estimate has become noise. This failure is examined in
Section~\ref{sec:leak}: it is not a consequence of anharmonicity alone, and it
has a methodological consequence we adopt throughout: \emph{the basis is built
from the shapes only}, and no ranking used here leans on identified
dissipation.

\subsection{One mechanism behind the damping failure: inter-modal leakage}
\label{sec:leak}

The rule just adopted---\allowbreak{}build the basis from shapes alone---\allowbreak{}was reached empirically, but it has a mechanism, and the mechanism indicates when it is needed.
In a single modal equation with the attachment nonlinearity condensed onto it (a forced Duffing oscillator), a window-wise linear fit replaces the cubic force by the equivalent stiffness that matches it in mean square over the response and leaves a residual that is a function of the displacement alone.
When the displacement-fit residual is orthogonal to velocity, it does not bias the fitted damping. The relevant boundary terms vanish in the long-window limit for a bounded response, in expectation for a stationary response, and exactly when the window ends have equal displacement magnitude.
In physical coordinates the tangent stiffness carries a fluctuating rank-one term whose direction is not an eigenvector of the underlying linear problem, so it couples modes. With every mode observed, the fitted damping of a window is exactly $\bC+\bpsi\bgamma^{\mathsf{T}}$, where $\bgamma$ contains the velocity coefficients in the simultaneous regression of the nonlinear force on displacements and velocities (Section~\ref{sec:coincide}). The damping correction vanishes when the force residual after projection onto the displacement snapshots is orthogonal to the velocity snapshots after the same projection. Orthogonality to raw velocities alone is insufficient when displacement and velocity regressors are correlated. The fitted correction can therefore reflect both decaying-window boundary terms and correlations among participating coordinates.
In the multi-mode configurations tested, at matched engagement, the identified damping departed from the reference once a second mode was present, grew with the number of modes and changed with amplitude, so it cannot be corrected by a constant; the tests do not separate the two contributions, and the departure is established for those configurations, not as a general consequence of a second participating mode. For this attachment the basis is built from the shapes alone, a rule that does not depend on the attribution.
The bias concerns the real parts of the characteristic values, the identified damping. For their imaginary parts, the frequencies, the derivation shows only that for a single mode the window average sets them through the equivalent stiffness; with several modes they were not tested against an equivalent-linear reference, and the frequency gate compares them with the frequency of the projected response, not with such a reference.
The frequency gate does not certify the shape, and nothing in the paper depends on separating the two contributions, because the bases built here use shapes only.
The derivation, the numerical tests and the limits of the argument are in Supplementary Section~\ref{S-app:leak}.

\section{Containment of the identified directions}\label{sec:select}

A robustness family must do two jobs for a ROM: fix \emph{which} subspace, and
fix the \emph{order} in which its directions are added. The construction does
the first and, we find, not the second.

\subsection{The leading singular vector is not the linear mode}

Each mode's robustness matrix mixes its linear mode with its neighbors. Per mode, the leading singular vector is \emph{not} the linear mode: %
its correlation against it is $\mathrm{MAC}=0.89$--$0.96$, $0.85$--$0.95$ and $0.95$--$0.98$
for modes~$1$--$3$ over the three releases%
, with second singular
value ratios %
$\sigma_2/\sigma_1$ of $\bS_m$ of $0.20$--$0.23$, $0.23$--$0.26$ and $0.21$--$0.27$%
. For mode~1 the
rotation can be written down---\allowbreak{}the span is essentially $\{\phi_1,\phi_2\}$
and %
the decomposition returns $u_1=0.956\,\phi_1+0.294\,\phi_2$ in draw~0%
, the
physically meaningful pair
rotated by $12$--$19^\circ$ over the three releases%
. The global robustness matrix is the alternative tested. Its columns are the unit shape of each of
the modes~1--6 in each window, multiplied by the root-mean-square modal displacement of that window (the
weight); a basis of dimension $P$ is its first $P$ left singular vectors. The resulting ROM has a larger
error than frequency ordering at every dimension and is non-monotone in $P$ in all three releases
(Fig.~\ref{fig:select}b, Table~\ref{tab:select}). Its singular values, three variants of the
construction, which show that the non-monotone behavior belongs to the construction, and the result for a \emph{tap}, a concentrated release given as an initial
velocity at the station, are in Supplementary Section~\ref{S-sec:globaldetail}. The slow convergence that \citet{stein2025}
report on the von K\'arm\'an beam, where it forced a $1\,\%$ contribution threshold in place of a cutoff,
may have a common cause with it; this is not tested.

\subsection{Deflation}

The repair is to remove a chosen reference direction before decomposing. For
mode $m$, with $\bPhi_{0,m}$ the unit-norm characteristic shape of mode $m$ from
the lowest-amplitude window,
\begin{equation}
\bD_m=\big(\bI-\bPhi_{0,m}\bPhi_{0,m}^{\mathsf{T}}\big)\bS_m ,
\label{eq:deflate}
\end{equation}
and decompose $\bD_m$ instead. Its unit leading left singular vector,
$\bu_m^{\mathrm{res}}$, is the \emph{correction} rather than a blend, and the
basis becomes $\{\bPhi_{0,m},\bu_m^{\mathrm{res}},\dots\}$, ordered by physical role instead of
by variance across the family. The reference is a choice, not a
result: we use the lowest-amplitude window because it is the near-linear limit
and is independently validated against the linear poles. On the clean records
the linear mode as reference returns identical containment dimensions and ranked
corrections on both structures; the family mean of the shapes does not
(Supplementary Section~\ref{S-app:noise}). Deflation isolates a single correction for
modes~1 and~3, %
whose second residual singular value ratios are $0.0034$--$0.0060$ (direction $+1.00\,\phi_2$)
and $0.0238$--$0.0450$%
. %
Mode~$2$ retains a second significant residual direction ($0.17$--$0.32$)%
, and for that
mode deflation does not sharpen the grading in every release: %
in draw~$0$ the ratio is $0.25$ before deflation and $0.32$ after%
.

\subsection{Directional containment and the containment dimension}\label{sec:closure}

On the attached beam the corrections turn out not to be new directions at all.
Mode~1's correction is its adjacent higher mode, $\phi_2$; those of modes~2--5
point downwards, mode~2's mainly onto $\phi_1$ and those of modes~3--5 mainly
onto $\phi_2$, in every release.
All lie inside the span of the ten near-linear shapes, %
to within $7.7$--$8.0\times10^{-4}$ (mode~$1$) to $0.0289$--$0.0294$ (mode~$5$)%
.
Moreover the near-linear shapes $\bPhi_0$ equal the linear normal modes to
within 
$8.4\times10^{-4}$--$1.2\times10^{-3}$%
, and a ROM
on $P$ tracked shapes reproduces a ROM on $P$ exact linear modes to the same
precision. This is an observation for these structures, whose damping is
proportional apart from one local dashpot on the beam; it is not a property of
damped structures in general, because with non-proportional damping a near-linear
damped shape need not equal an undamped normal mode. On this structure the free-decay basis is numerically equivalent to classical modal truncation at the reported precision. Section~\ref{sec:spectrum} explains why, and Table~\ref{tab:select} confirms that frequency ordering of the
deflated shapes is then the right order: monotone in $P$, and closer to the full model at every
dimension than the single global robustness matrix.

\begin{table*}[tp]
\centering
\caption{Basis construction compared on the forced response of the attached
beam to the benchmark pulse load $f(x)\,g(t)$ of Eq.~\eqref{eq:pde} scaled by
$A=2.88$, in place of the harmonic right-hand side of Eq.~\eqref{eq:attached}
(normalized root-mean-square error, NRMSE, in the attachment displacement; unit error is the error of predicting zero). POD is
trained on the response being reproduced and is a favorable information
baseline, not a competitor, whose variance optimality does not make it an error-optimal Galerkin model; see Section~\ref{sec:transfer}. The frequency-ordered column is the
same for all three releases to $7.5\times10^{-6}$; the global column is the
range over them. That matrix is the six-mode, window-weighted one defined in Section~\ref{sec:select}; its numerical rank is six %
(singular values above $10^{-2}$ of the largest; the seventh is at most $3.3\times10^{-3}$), an effective-rank choice,
 so a dash marks $P=8$ and $9$, where its entries would rest on directions the construction does not contain.}
\label{tab:select}
\small
\begin{tabular}{rccc}
\toprule
$P$ & frequency-ordered $\bPhi_0$ & one global robustness matrix & POD (forced) \\
\midrule
$2$ & $0.449$ &
$0.690$--$0.885$%
&
$0.446$%
\\
$4$ & $0.308$ &
$0.430$--$0.488$%
&
$0.195$%
\\
$6$ & $0.178$ &
$0.185$--$0.194$%
&
$0.094$%
\\
$8$ & $0.090$ & --- &
$0.055$%
\\
$9$ & $0.087$ & --- &
$0.048$%
\\
\bottomrule
\end{tabular}
\end{table*}

\begin{figure*}[tp]
\centering
\includegraphics[width=\linewidth]{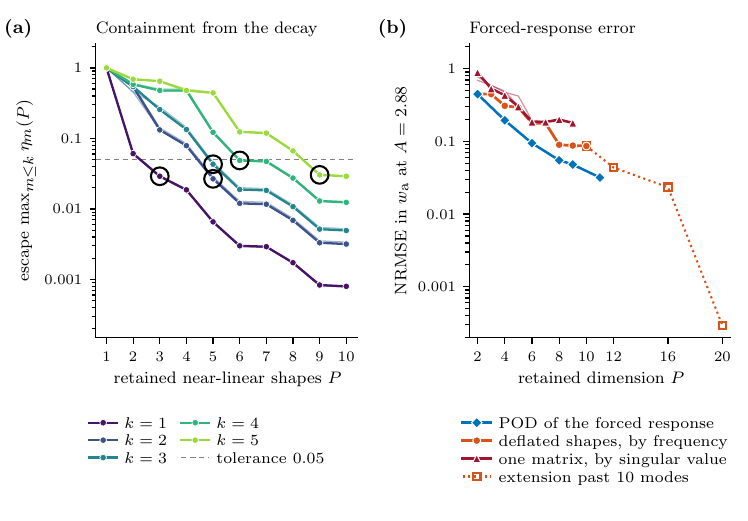}
\caption{Selecting the reduction subspace. (a)~The directional-containment diagnostic
$\max_{m\le k}\eta_m(P)$ of Eq.~\eqref{eq:escape}, computed from the free decay alone; rings mark the smallest
$P$ meeting the tolerance for each $k$. (b)~The three candidate constructions
on the forced problem. Stacking the whole swept family into one robustness matrix (legend: by singular value, that is, the left singular vectors of the stack in the order of their singular values) has the largest error of the three at every $P$, and is non-monotone in $P$ in every
release. Draw~0 (the median-energy release) is drawn heavy, the other releases as thin lines. The open squares in (b) extend the
frequency-ordered basis with linear modes past the ten tracked ones: $4.4\times10^{-2}$ at $P=12$, $2.3\times10^{-2}$ at $P=16$, and $2.9\times10^{-4}$ at $P=20$.}
\label{fig:select}
\end{figure*}

What the decomposition does contribute on such a structure is a test of the
truncation. The diagnostic we use for it is standard: projector residuals and the principal
angles between subspaces are long-established quantities for how far one subspace
fails to contain another \citep{knyazev2002,mohammadi2014}. What is new is the
input. The direction being tested is the amplitude dependence the decomposition
identified from a free decay, so the test needs neither the load nor a
model; model-based answers to the related question of which directions a reduction needs use the model instead
\citep{jain2018,buza2021,debono2026} (Section~\ref{sec:ssm}). Instead of asking whether energy balances on a candidate
subspace, ask whether the subspace \emph{contains the directions} of the amplitude
dependence the decomposition itself identified; we call this the
\emph{directional-containment diagnostic}. Define the escape of mode $m$'s
correction from the retained set,
\begin{equation}
\begin{gathered}
\eta_m(P)=\big\|\big(\bI-\bQ_P\bQ_P^{\mathsf{T}}\big)\,\bu_m^{\mathrm{res}}\big\| ,
\\ \bQ_P=\mathrm{orth}\,[\bPhi_{0,1},\dots,\bPhi_{0,P}] ,
\end{gathered}
\label{eq:escape}
\end{equation}
where $\mathrm{orth}[\cdot]$ denotes an orthonormal basis of the span of its
arguments, and retain the smallest $P$ with
$\max_{m\le k}\eta_m(P)<\epsilon_{\mathrm c}$ for the $k$ lowest modes that must
be represented. The containment tolerance $\epsilon_{\mathrm c}$ is unrelated to the
load width $\epsilon$ of Eq.~\eqref{eq:pde}. On the attached beam at
$\epsilon_{\mathrm c}=0.05$ this
gives $P=3$, $5$, $5$, $6$ and $9$ for $k=1,\dots,5$ in all three releases
 (Fig.~\ref{fig:select}a). It is computed
from the decay alone; no load enters. 
The containment dimensions on the beam carry a forced-response error of $8$ to $45\,\%$ (Table~\ref{tab:select}, Fig.~\ref{fig:select}b). The diagnostic decides one question, whether a candidate subspace contains the identified corrections; it does not decide whether a contained correction is important enough to retain, nor whether exchanging a modal direction for it improves a specified response, and a subspace that contains the corrections is not thereby one that reproduces the forced response.
 The number $k$ is the number of modes in the frequency band the reduced model is to cover, which is the band the release excites; it and the tolerance
are chosen before any test load is known, the smallest such $P$ is called the
\emph{containment dimension}, and since an unknown load implies no single $k$ we report it for each $k$ up to five. Unlike the imbalance criterion of
\ref{sec:eW} it varies with $P$ on a modal basis. It tests only the
direction of each unit correction vector: it omits the correction magnitudes and
every later residual singular vector.
On the three beam and five lattice releases, requiring every residual direction above $0.1$ of the leading one leaves all $120$ containment dimensions ($k=1$--$5$ at the three tolerances) unchanged,
because only mode~$2$ of the beam has such a direction ($0.17$--$0.32$ of the leading one; every other is at most $0.073$); weighting every residual direction by its singular value changes one of them,
and requiring every direction above $0.01$ of the leading one changes $31$, each toward a larger dimension or none within the ten tracked modes (Supplementary Section~\ref{S-sec:globaldetail}).
 It is not a bound on the error of the forced
response, and a failure of the corrections to be contained within the ten tracked modes is a diagnostic
outcome, not an instruction to enlarge the set.

One caveat is structural and belongs with the criterion. It may not be posed
over \emph{all} retained modes: in the cases computed here the topmost retained mode couples to the
first mode dropped: 
the tangent-stiffness element between modes $P$ and $P+1$ is nonzero for every $P$ up to $23$ in all four configurations of Section~\ref{sec:spectrum}
(the smallest value is $0.27$ of its median over $P\le10$), so the smallest escape computed over every retained direction was $0.217$ on the beam and $0.479$ on the lattice
for $P\le10$ (it was computed for $P\le10$ only, because corrections of modes above $10$ are not tracked). The coupling vanishes when the attachment is a node of mode $P$ or $P+1$: for a spring at midspan, constructed here and not part of the
paper's records, it vanishes at $23$ of the $23$ values of $P$, and the statement does not apply there.
 Pose it on the $k$ modes the reduced model must represent and read
$P-k$ as the buffer, which is not a constant---\allowbreak{}%
here $2$, $3$, $2$, $2$ and $4$ for $k=1,\dots,5$%
---\allowbreak{}and so must be evaluated.

Section~\ref{sec:ssm} compares the dimension the diagnostic returns with an invariant-manifold
reduction of a Rayleigh-damped variant of the beam.

\section{The spectral criterion: when corrections leave the modal span}\label{sec:spectrum}

Section~\ref{sec:select} found that on the attached beam the amplitude
corrections lie inside the span of the low linear modes, so the construction
reproduces modal truncation there. The natural reading is that this is a
property of the nonlinearity we chose---\allowbreak{}a grounded spring at one station is
rank one in modal coordinates, $\bpsi\bpsi^{\mathsf{T}}$, and can only re-mix
existing modes. That reading is incomplete. The reading developed below accounts exactly for
the chain of \citet{stein2025} and gives an untested explanation for their
von K\'arm\'an beam.

\subsection{The filtering quantity}

The tangent stiffness is the derivative of the restoring force with respect to
displacement at a given state: the stiffness that a small additional motion
sees. For a hardening element it grows with amplitude, and its change
$\Delta\bK$ from the linear stiffness is what rotates the mode shapes. Let the tangent stiffness at some operating amplitude be $\bK+\Delta\bK$ with
$\bK=\mathrm{diag}(\omega_i^2)$. For a simple eigenvalue and a perturbation small compared with its distance to the other eigenvalues, the perturbed $m$th eigenvector
acquires, to first order, an amplitude in mode $i$ of size
\begin{equation}
\delta v_{im}\;=\;\frac{\Delta K_{im}}{\omega_m^2-\omega_i^2}\,,
\qquad i\neq m .
\label{eq:pert}
\end{equation}
The numerator is set by the nonlinearity and the operating amplitude; the
denominator, the spectral gap, by the linear spectrum. The gap acts as a low-pass filter on the perturbation: a mode far above the perturbed one receives a small amplitude, which we call \emph{spectral filtering}. To first order, escape of high-mode amplitude therefore needs the numerator to keep pace with the spectral gap, and there are two
distinct ways for that to happen: a spectrum that stops growing, or a
perturbation whose coupling to distant modes is itself large. A uniform
Euler--Bernoulli beam has $\omega_i^2\propto i^4$, a demanding denominator. The
dispersion relation of a mass--spring lattice (natural frequency against mode number) instead levels
off at a maximum frequency, the \emph{band edge}, so the upper modes crowd together and their gaps to
the low modes stop growing.

Equation~\eqref{eq:pert} is first-order eigenvector perturbation theory, and the
ratio it isolates is not new. That mode-shape distortion is governed by the
coupling perturbation taken relative to the spacing of the unperturbed
eigenvalues, rather than by the physical origin of the perturbation, is the
conclusion of the mode-localization and eigenvalue-veering literature
\citep{hodges1982,pierre1987,pierre1988,pierre1989}, and in modal analysis the rotation
that a stiffness perturbation imposes on the mode shapes depends in the same way on the
closeness of the modes \citep{lopezaenlle2024}; there the perturbation is
structural disorder or model error, and the general bound is the $\sin\Theta$ theorem of
\citet{davis1970}. We take that mechanism and carry it to amplitude dependence,
where the perturbation is the tangent-stiffness change with amplitude and the
numerator is not free to be chosen. What is quantified below is therefore how
$\Delta K_{im}$ behaves across nonlinearities of different form on a fixed
structure, and what that implies for a basis built from a free decay---\allowbreak{}not
the identification of the ratio itself.

This is a prediction and it is falsifiable: on a beam, changing a
\emph{transverse} stiffness nonlinearity from rank-one to dense, or from smooth
to support-changing, should not move the outcome, while changing the structure
to one whose spectrum saturates should.

\subsection{Three transverse nonlinearities on a beam}

We test that on the same simply supported beam with three qualitatively
different nonlinearities (Fig.~\ref{fig:systems}b--d), each driven to a
comparable shape change, and compute the perturbed-shape slope $p$ of the first eigenvector of
$\bK+\Delta\bK$, the exponent $p$ of a least-squares fit $|v_{i1}|\propto i^{p}$ to its components $\bv_1=\sum_i v_{i1}\bPsi_i$ in the linear modes (a static test, not an identification); the more negative it is, the less a basis of low modes misses.

\begin{enumerate}
\item A grounded cubic spring at one station, giving a rank-one perturbation
$\Delta\bK=3k_3\langle w_{\mathrm a}^2\rangle\,\bpsi\bpsi^{\mathsf{T}}$.
\item A cubic elastic foundation distributed over a sub-interval
$\mathcal{I}=[0.13,0.41]$, for which the perturbation
$\Delta K_{ij}=3k_3\int_{\mathcal{I}}\phi_i\phi_j w^2\,\mathrm{d}x$
is dense---\allowbreak{}$85.3\,\%$ of its norm is off-diagonal.
\item A stiff one-sided contact at depth $d$ over the same interval---\allowbreak{}a
\emph{support-changing} nonlinearity, whose tangent stiffness switches rather
than scaling smoothly. The contact force per unit length is
$k_{\mathrm c}\max(0,-(w+d))^2$, a stiff penalty that acts only where the beam passes
below depth $d$; being quadratic in the penetration, it is continuous with a
continuous slope (a $\mathcal C^1$ penalty), so the integrator can step through the
contact events.
\end{enumerate}

These are static tests: the eigenvector is that of the tangent stiffness of each nonlinearity, not of a dynamically generated in-band decay.

The rank-one perturbation is $\Delta\bK=3\times10^{4}\,\bpsi\bpsi^{\mathsf{T}}$ on the beam and
$1\times10^{2}\,\bpsi\bpsi^{\mathsf{T}}$ on the lattice; the tangents of the distributed foundation ($k_3=1\times10^{4}$) and of the
contact ($k_{\mathrm c}=1\times10^{6}$, depth $d=0.05$) are averaged over a prescribed first-mode cosine field of amplitude
$1.2$ and not over a record. The exponents are slopes of a logarithmic least-squares fit over modes $3$--$20$, so they are finite-range slopes and not asymptotic exponents, and a lattice
of $24$ modes cannot show an asymptotic one. Identified free decays are tested only for the beam with the point spring and for the lattice (Sections~\ref{sec:freeid} and~\ref{sec:lattice}).
The outcome (Table~\ref{tab:spectrum}) is that all three give exponents near
$-4$ and all three retain a negligible squared shape content above mode ten
(Table~\ref{tab:spectrum}), the contact case included, although its perturbed leading shape is
unrecognizable as the linear mode.
The contrast between the lattice and the beams is a factor of $61$--$2430$ in squared shape content and of
$3.0$--$69$ in quadratic modal energy; the order is the same. The dense distributed perturbation retains no more squared shape content above mode ten than the rank-one perturbation, and the two exponents agree within their standard errors. In these static tests the form of the nonlinearity does not move the exponent.%

\begin{table*}[tp]
\centering
\caption{Perturbed-eigenvector content for four systems. The exponent is the
power-law decay of $|v_{i1}|$ fitted over $i=3\dots20$. The beam rows share a structure and differ in nonlinearity; the last row has a rank-one nonlinearity of the same form as the first and differs in structure, attachment vector and scale (Supplementary Table~\ref{S-tab:subst}). The fourth column fits the
same power law separately to the numerator $|\Delta K_{i1}|$ and the
denominator $|\omega_1^2-\omega_i^2|$ of \eqref{eq:pert}, over the same
window; the denominator exponent is used in place of the spectrum-growth ratio
$\omega_{10}^2/\omega_1^2$. The shape tail is the squared shape content above mode~10, $\sum_{i>10}v_{i1}^2$, which equals the mass-norm content and the kinetic-energy share of the eigenmode at fixed shape;
the quadratic and potential tails are its shares of the quadratic modal energy $\tfrac12(\dot a_i^2+\omega_i^2a_i^2)$ and of the linear potential energy $\tfrac12\omega_i^2a_i^2$ above mode~10.}
\label{tab:spectrum}
\scriptsize
\setlength{\tabcolsep}{2pt}
\resizebox{\linewidth}{!}{%
\begin{tabular}{llcccccc}
\toprule
structure & nonlinearity & exponent & num./den. & shape tail & quad. tail & pot. tail & $\mathrm{MAC}(v_1,\phi_1)$\\
\midrule
beam    & point spring (rank 1) & $-4.04$ & $-0.01/4.00$ & 
$1.8\times10^{-7}$ & $3.5\times10^{-4}$ & $6.9\times10^{-4}$%
 & $0.626$\\
beam    & distributed (dense) & $-4.67$ & $-0.38/4.00$ & 
$1.5\times10^{-7}$ & $1.9\times10^{-4}$ & $4.2\times10^{-4}$%
 & $0.570$\\
beam    & one-sided contact & $-4.12$ & $-0.86/4.00$ & 
$5.8\times10^{-6}$ & $4.3\times10^{-3}$ & $8.9\times10^{-3}$%
 & $0.476$\\
lattice & point spring (rank 1) & $\mathbf{-1.51}$ & $0.31/\mathbf{1.77}$ & 
$3.6\times10^{-4}$ & $1.3\times10^{-2}$ & $2.6\times10^{-2}$%
 & $0.679$\\
\bottomrule
\end{tabular}}
\end{table*}

Fitting the numerator and the denominator of \eqref{eq:pert} separately attributes the change of exponent to the spectrum: on the beams the denominator fixes it and the numerator is flat (Supplementary Section~\ref{S-sec:spectrumdetail}).

\subsection{Two routes to escape}

The last row tests the denominator. A fixed--fixed mass--spring lattice carries a rank-one nonlinearity of the same form, so the difference is mainly attributable to the spectrum; Supplementary Table~\ref{S-tab:subst} separates the spectrum from the attachment vector. Its dispersion relation saturates:
$\omega_{10}^2/\omega_1^2=87.6$ against $10^4$ for the beam. The denominators
in \eqref{eq:pert} stop growing, the filtering stops, and the exponent changes
from $-4.04$ to $-1.51$. Quantified on identified rather than static quantities,
the same contrast appears in the escape \eqref{eq:escape}: for modes~1--5 the
lattice escapes exceed the beam's by factors of
$51$--$55$, $23$--$26$, $13$--$15$, $9.1$--$9.6$ and $6.3$--$6.6$ (Fig.~\ref{fig:lattice}a)%
. The directional-containment diagnostic of Section~\ref{sec:closure} cannot be met
within the tracked set for $k\ge2$ on the lattice, against $P=5$ on the
beam.

Exchanging the spectrum and the attachment vector of the two rank-one rows one at a time confirms that the spectrum is the factor that moves the exponent (Supplementary Section~\ref{S-sec:spectrumdetail}).

We did not simulate a von K\'arm\'an beam; what follows applies a published mechanism
to the published result and does not test it. The von K\'arm\'an beam of \citet{stein2025} has the
same $i^4$ denominator, yet its robustness matrix yields no clear cutoff. Its nonlinearity, the
membrane effect, couples \emph{transverse} bending to \emph{axial} modes lying two orders of magnitude
higher in frequency ($16.35$ against $3152.1$~rad/s), that is, across \emph{mode families}, the sets of
modes of one kind of deformation. The axial coordinates are \emph{quasi-statically slaved} to the
bending motion, and the reduced dynamics lie on a slow manifold parameterized by the transverse
coordinates \citep{jain2018}, an instance of the slow--fast decomposition of \citet{haller2017}. The
relevant numerator $\Delta K_{im}$ is then proportional to the membrane force and is not small, so
escape from the bending span is driven by the numerator, not by a small denominator; the same large gap
is what makes amplitude-dependent directions obtained by static condensation or modal derivatives valid
there \citep{haller2017,guo2026}. Whether the free-decay robustness basis of \citet{stein2025} recovers that
correction was not tested here.

The three-degree-of-freedom chain of \citet{stein2025}, whose spring sits at a node of the second mode, is an exact instance of the same route (Supplementary Section~\ref{S-sec:spectrumdetail}).

The practical summary is a two-part test rather than a structural taxonomy: for a given
nonlinearity and operating amplitude, form $\Delta\bK$, compare its off-diagonal entries with the
spectral gaps, and expect robustness directions to earn a place in the basis only where the ratio does
not decay. On the three transverse stiffness nonlinearities tested statically on the beam it decays as
about $i^{-4}$; on a lattice, a periodic structure, or a nonlinearity that couples across mode
families, it need not.

\subsection{The rank-one limit: why the identified and model-based directions coincide}\label{sec:coincide}

The near-coincidence invoked above is not incidental, and quantifying it bounds
what the route can claim. After the $P-1$ retained shapes are projected out, the
identified correction and $\btheta$ agree to
$\mathrm{MAC}=0.9948$ on the lattice and to $1.0000$ on the attached beam.

\paragraph{The exact rank-one shape} For a tangent stiffness $\bK+c\,\bpsi\bpsi^{\mathsf{T}}$,
a rank-one perturbation of $\bK=\mathrm{diag}(\omega_i^2)$, an eigenpair $(\tilde\omega^2,\bv)$
satisfies $(\tilde\omega^2\bI-\bK)\bv=c\,(\bpsi^{\mathsf{T}}\bv)\,\bpsi$, so that, whenever
$\tilde\omega^2$ is not a linear eigenvalue,
\begin{equation}
\bv\;\propto\;(\tilde\omega^2\bI-\bK)^{-1}\bpsi ,\qquad
v_j\;\propto\;\frac{\psi_j}{\tilde\omega^2-\omega_j^2} ,
\label{eq:rankone}
\end{equation}
exactly and at any engagement $c$. This is the classical result for a rank-one
modification of a symmetric eigenvalue problem
\citep{weissenburger1968,golub1973,bunch1978}. On the modes $j\ge P$ outside the
retained set, the perturbed first mode of Eq.~\eqref{eq:rankone}, whose eigenvalue is
$\tilde\omega_1^2$, differs from $\btheta=\bK^{-1}\bpsi$, whose content is $\psi_j/\omega_j^2$, only by the
factors $\omega_j^2/(\omega_j^2-\tilde\omega_1^2)$, which approach one when
$\omega_j^2\gg\tilde\omega_1^2$, and the amplitude enters only through
$\tilde\omega_1^2$. The coincidence with $\btheta$, the collinearity of successive
perturbation orders and the absence of rotation with amplitude reported below
therefore follow from Eq.~\eqref{eq:rankone} while $\tilde\omega_1^2$ stays well below
$\omega_P^2$. What the identification adds is that a free decay recovers this direction
without being given $\bpsi$. For a perturbation of rank $r$,
$\sum_{k=1}^{r}c_k\bpsi_k\bpsi_k^{\mathsf{T}}$, the same algebra places $\bv$, for a given eigenvalue $\tilde\omega^2$, in the span
of the vectors $(\tilde\omega^2\bI-\bK)^{-1}\bpsi_k$, $k=1,\dots,r$, a subspace of dimension at most $r$ that itself moves with $\tilde\omega^2$, with weights
$c_k\bpsi_k^{\mathsf{T}}\bv$ that change with the shape itself, so the direction can rotate
within that subspace and with it as the amplitude changes; that is the separation computed in the paragraph
\emph{The boundary} below and in Section~\ref{sec:sep}.

\paragraph{The identified shapes obey the same relation exactly} Equation~\eqref{eq:rankone} concerns the eigenvectors of a tangent stiffness, whereas the identification returns those of a fitted state-rate operator, a different object; for a nonlinearity at one station the two are linked exactly. In modal coordinates the equations of motion are $\ddot\ba+\bC\dot\ba+\bK\ba=-\bpsi\,g(t)$ with $g=k_3(\bpsi^{\mathsf{T}}\ba)^3$. The least-squares fit of the state rate on the state over a window (Section~\ref{sec:gcvd}) reproduces the linear terms exactly and replaces $g$ by its least-squares projection $\bbeta^{\mathsf{T}}\ba+\bgamma^{\mathsf{T}}\dot\ba$ on the state, so that the fitted acceleration operator is
\begin{equation}
\bK_{\mathrm{fit}}=\bK+\bpsi\bbeta^{\mathsf{T}},\qquad
\bC_{\mathrm{fit}}=\bC+\bpsi\bgamma^{\mathsf{T}},
\label{eq:fitrank}
\end{equation}
a rank-one modification of each block, with $\bK_{\mathrm{fit}}$ in general not symmetric. Let $\bv$ be the complex displacement part of the column-state eigenvector paired with $\lambda$, the conjugate of the corresponding displacement column of $\bPhi$ under Eq.~\eqref{eq:diagform}. Before realification, this eigenpair satisfies $(\lambda^2\bI+\lambda\bC_{\mathrm{fit}}+\bK_{\mathrm{fit}})\bv=\bm{0}$, hence $(\lambda^2\bI+\lambda\bC+\bK)\bv=-(\bbeta^{\mathsf{T}}\bv+\lambda\bgamma^{\mathsf{T}}\bv)\,\bpsi$ and, whenever $\lambda$ is not a pole of the linear system,
\begin{equation}
\begin{gathered}
\bv\;\propto\;(\lambda^2\bI+\lambda\bC+\bK)^{-1}\bpsi ,\\
v_j\;\propto\;\frac{\psi_j}{\lambda^2+\lambda c_j+\omega_j^2}\ \text{for modal damping}.
\end{gathered}
\label{eq:fitres}
\end{equation}
The amplitude therefore enters an identified shape only through its own fitted pole, whatever $\bbeta$ and $\bgamma$ are, and the spectral gap measured from that pole filters the amplitude dependence exactly; Eq.~\eqref{eq:rankone} is the undamped form, with $\lambda^2=-\tilde\omega^2$. The statement assumes what the records here supply: every modal coordinate observed, no noise, a nonlinear force along one direction and a state block of full column rank. Centering the window changes $\bbeta$ and $\bgamma$ but not the structure. In physical coordinates with mass matrix $\bM$ the column of the fitted acceleration operator is $\bM^{-1}\bpsi$ and the shape is proportional to $(\lambda^2\bM+\lambda\bC+\bK)^{-1}\bpsi$; for $r$ stations the operator differences have rank at most $r$, and for a given pole the shape lies in the span of the $r$ vectors $(\lambda^2\bI+\lambda\bC+\bK)^{-1}\bpsi_k$. The first-order formula \eqref{eq:pert} is the special case of small engagement with $\bbeta\approx3k_3\langle w_{\mathrm a}^2\rangle\bpsi$ and $\bgamma\approx\bm{0}$, which the fitted coefficients satisfy only approximately.
On the six lattice and four beam releases of the paper, re-integrated and identified with the code that produced them, every window has a state block of full column rank and gives a second singular value of $\bK_{\mathrm{fit}}-\bK$
of at most $2.8\times10^{-8}$ of the first on the lattice and $9.0\times10^{-6}$ on the beam, whose state block is the less well conditioned; the complex eigenvectors agree with their appropriately paired resolvent directions in Eq.~\eqref{eq:fitres} to $1-\mathrm{MAC}$ at most $2.0\times10^{-15}$. The dominant-component-normalized tails, compared both before and after applying the same realification, agree to a relative error of $6.8\times10^{-7}$ (Supplementary Section~\ref{S-sec:rankone}).
The first-order formula misses those tails by a median of $13$ to $104\,\%$ per release, and on the three in-band beam releases, whose modes above $10$ move only as the force drives them,
$\bbeta^{\mathsf{T}}\bpsi$ has the opposite sign to the tangent value in every window.
 The ratio of Eq.~\eqref{eq:pert} is therefore a first-order account of a filter that, at rank one, the identified shapes obey exactly.

\paragraph{The mechanism} To first order in the attachment engagement, the
departure of mode~$1$ from its near-linear reference has content
$\psi_j\psi_1/(\omega_1^2-\omega_j^2)$ on mode~$j$, while $\btheta=\bK^{-1}\bpsi$
has content $\psi_j/\omega_j^2$. For $j$ well above the retained set
$\omega_1^2-\omega_j^2\to-\omega_j^2$, so the two coefficient vectors become
parallel---and the retained span removes exactly the low $j$ at which the
approximation would fail. This is why, in the sensitivity analysis of eigenvectors
\citep{fox1968,nelson1976}, the contribution of truncated modes is replaced by a static
correction \citep{wang1991}. %
Over the modes $j\ge P$ outside the $P-1$ retained shapes, with $P=6$, the two agree to
$\mathrm{MAC}=0.99999995$ on the beam and $0.99995349$ on the lattice, the ratio
$|(\omega_1^2-\omega_j^2)/(-\omega_j^2)|$ spanning $0.9992$--$1.0000$ and $0.9709$--$0.9961$
respectively.
 The computed projected alignments order the same
way, the lattice being the looser of the two because its spectrum is bounded.
A rank-one attachment therefore has a preferred enrichment direction fixed by the
modal denominators, and both constructions find it.

\paragraph{Weak rotation of the escaping direction over the tested range} Equation~\eqref{eq:rankone} fixes
the escaping direction up to the factors $\omega_j^2/(\omega_j^2-\tilde\omega_1^2)$, so it cannot
rotate appreciably while $\tilde\omega_1^2\ll\omega_P^2$. On the lattice, where
$\tilde\omega_1^2$ is the larger fraction of $\omega_P^2$, Eq.~\eqref{eq:rankone} moves the
escaping direction at $P=6$ by less than $3\times10^{-5}$ in $1-\mathrm{MAC}$ between $1.5$ and
$34\,\%$ mode-1 stiffening, so the direction cannot account for the crossover of
Section~\ref{sec:lattice}---$\btheta$ closer in $24$ of the $30$
dimension-release pairs below the resonance jump, the correction closer above it from $P=6$
and in one release already at $P=5$. The identification reproduces the fixed direction on
the tap record of the attached beam, where over the whole decay the identified escaping direction keeps
its alignment with $\btheta$ while only its magnitude grows (Supplementary
Section~\ref{S-sec:spectrumdetail}). The small rotation predicted by Eq.~\eqref{eq:rankone} does not establish the cause of the error crossover. The sensitivity of the Galerkin response to small differences between the appended directions has not been isolated.

\paragraph{What this costs the route} For a nonlinearity of rank one at a known
station, the identified correction carries no directional information beyond
the resolvent direction of Eq.~\eqref{eq:fitres}, of which $\bK^{-1}\bpsi$ is the high-frequency-tail approximation, exact only in the limit $\tilde\omega_1^2/\omega_j^2\to0$: the claim available to the basis-inference stage of the decay route is not a
more accurate direction but the \emph{same} direction obtained, under full-state observation,
without the location of the nonlinearity. The direction $\btheta$ requires $\bpsi$, which on
a measured structure is usually the unknown, and the flexibility $\bK^{-1}$ of a mass-normalized linear
model. An input--output modal test or a finite-element model supplies that flexibility, and
load-dependent Ritz vectors have been extracted from measured flexibility
\citep{sohn2001}; an output-only test such as a free decay returns $\bM^{-1}\bK$ and unscaled mode shapes,
so the flexibility needs a mass matrix \citep{ibrahim1983dyn} or modal masses from an additional step such as a known mass change
\citep{anastasio2019}. Output-only identification of the nonlinearity itself from free decay
also exists, within a field reviewed by \citet{noel2017}, but it assumes the location and
the functional form of the nonlinearity \citep{anastasio2019}. From a free decay, the model
route therefore needs the location and the modal scaling, and the identified correction
needs neither; a reduced model built on either basis still uses the governing equations, the station, the damping and the load. Higher rank and a nonlinearity spanning two masses are taken up in
Section~\ref{sec:sep}, and partial observation in Section~\ref{sec:transfer}.

\paragraph{The boundary} Rank one constrains the enrichment to a single resolvent direction at each pole. Higher rank permits this alignment to fail, as in the examples below, but does not by itself require separation. Generalizing $\btheta$ to $\bK^{-1}\Delta\bK\bPsi_1$, the static response to the tangent force on mode~$1$, which reduces to $\bK^{-1}\bpsi$ for $\Delta\bK=c\,\bpsi\bpsi^{\mathsf{T}}$, gives a comparison at any rank. At a matched mode-$1$ amplitude the grounded spring and the lattice have $\mathrm{rank}\,\Delta\bK=1$ and the true shape departure agrees with $\btheta$ to $\mathrm{MAC}=0.999998$ and $0.999776$; the distributed foundation and the one-sided contact have $\mathrm{rank}\,\Delta\bK=14$ and agree only to $0.264$ and $0.107$. The rank-$r$ form of Eq.~\eqref{eq:rankone} is the reason: the weights $c_k\bpsi_k^{\mathsf{T}}\bv$ move with the shape, and $\bK^{-1}\Delta\bK\bPsi_1$ holds them at their linear values. What distinguishes rank one is that every perturbation order adds escaping content along nearly one vector, so successive orders are collinear in the escaping subspace (Supplementary Section~\ref{S-sec:spectrumdetail}).

\subsection{An interpolating family}\label{sec:family}

\begin{figure*}[tp]
\centering
\includegraphics[width=\linewidth]{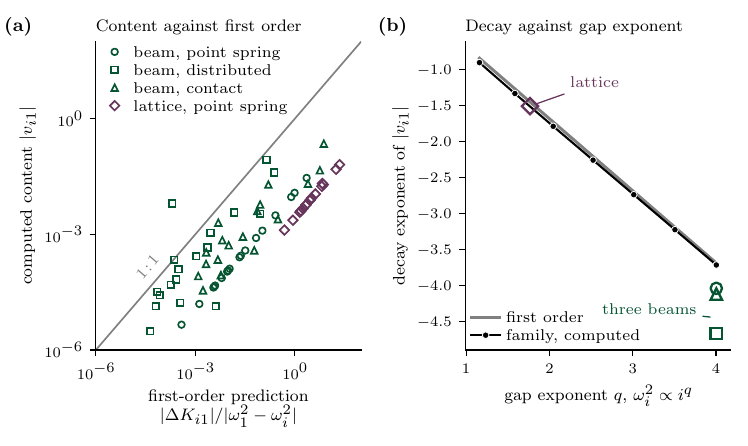}
\caption{The spectral criterion as a controlled family. (a) Computed perturbed-eigenvector
content against the first-order prediction for the four systems of Table~\ref{tab:spectrum}, over
$i=3$--$20$, with the $1\!:\!1$ line. The point-spring systems lie on lines parallel to it, with a ratio to
the prediction that varies by
less than $17\,\%$%
, so a constant offset leaves the fitted exponent correct. (b) Fitted decay exponent against the spectral gap exponent
for the interpolating family, with the attachment vector and the perturbation level held fixed,
and the four published systems placed at their own computed gap exponents. Each marker in (b) is
one system or one family member; the family is a single rank-one point spring throughout, so the
only quantity varying along the curve is the spectrum.}
\label{fig:family}
\end{figure*}

Four systems can be read as four anecdotes: the beams differ from the lattice in their
attachment vector, their nonlinearity and their mode shapes as well as in their spectrum, so the
comparison of Table~\ref{tab:spectrum} is not controlled. We therefore remove every difference
except the one under test. Holding the attachment vector, the perturbation form and the
perturbation level fixed, and varying only the spectrum as $\omega_i^2=\omega_1^2\,i^{\,q}$ for
$q=1$ to $4$, the numerator exponent is pinned at
$+0.313$
by construction, and the fitted decay exponent of $|v_{i1}|$ falls monotonically from
$-0.909$ at $q=1$ to $-3.718$ at $q=4$%
, tracking the first-order prediction to
$0.065$
at every member (Fig.~\ref{fig:family}b). The four published systems sit on that curve at their
own computed gap exponents.

Two controls separate the gap from what could be confounded with it. Rescaling each system so
that the leading relative perturbation $|\Delta K_{11}|/\omega_1^2$ takes a common value moves
the exponents by at most
$0.50$
and leaves the beam--lattice separation intact, so the shallower lattice decay is not a larger
perturbation. Refitting every exponent over $(3,20)$, $(3,12)$, $(5,20)$ and $(2,24)$ moves
individual values by up to
$0.64$%
, so no single exponent should be read to better than a few tenths; the separation between the
$q=1$ and $q=4$ ends, however, is
$2.75$ to $2.86$
across all four windows, so the claim does not rest on a fitting choice.

First order earns its place as a predictor of the \emph{exponent} and not of the size.
Fig.~\ref{fig:family}a overlays the computed content on the prediction: the point-spring systems
lie on lines parallel to the diagonal, over-predicted by median factors of
$84$ and $375$
but with a ratio that varies by less than $17\,\%$ over $i=3$--$20$, which is why the fitted
exponent is right. On the distributed and contact beams that ratio ranges over orders of
magnitude and the first-order exponent is correspondingly looser, missing the fitted value by
$0.28$ and $0.74$%
.

\subsection{Separation does not imply advantage}\label{sec:sep}

Rank one is also the case in which the lattice of Section~\ref{sec:lattice} sits, so the
one system where the corrections escape and the exchange succeeds is the one for which the
preceding argument says the model supplies the same direction. It is therefore fair to ask
whether separation of candidate enrichment directions is accompanied by an accuracy advantage in the additional comparisons below. No consistent accuracy advantage is established in these comparisons.

We placed grounded cubic springs at three masses of the same chain, which leaves the
spectrum untouched and makes $\mathrm{rank}\,\Delta\bK=3$. The directions separate as the
rank argument predicts: the agreement with $\btheta$ falls monotonically with engagement,
from $\mathrm{MAC}=0.970$ at $\kappa=6.5$ to $0.072$ at $\kappa=87$. The forced-response
accuracy does not follow. Driving at $\varOmega=\omega_1$ and scoring only the four amplitudes
whose full response is period one---the other four settle on non-period-one attractors, where
a pointwise comparison is not meaningful---the ratio of the error with $\btheta$ appended
to the error with the correction appended is
$1.01$, $0.97$, $1.00$ and $0.57$%
: a tie at
three amplitudes and $\btheta$ ahead at the fourth. Both appended directions have a smaller error than plain
modal truncation of the same dimension at all four.

A non-local element closes the remaining gap. On every system above, the station vector is
available from the model, so $\btheta$ can always be written down; a cubic element spanning two
masses has $\bpsi=\bPsi^{\mathsf{T}}(\be_p-\be_q)$, with the linear mode shapes $\bPsi_i$ as columns, and writing $\btheta$ down then requires
knowing both that the element acts on a relative displacement and which pair it spans. Repeating
the comparison on the chain of Section~\ref{sec:lattice} with such an element across masses 5 and
20, driven at mass 7, and scoring only the
$4$ of $6$
amplitudes whose full response is period one, the identified correction is the appended direction with the smaller error at
$2$ of $4$ amplitudes at $P=4$ and $1$ of $4$ at $P=6$%
, with ratios spanning
$0.55$ to $4.33$%
. Only these two dimensions are matched in total dimension, because the identification tracked six
modes and the augmented basis cannot be built wider; at $P=8$ and $P=10$ it remains
seven-dimensional and those columns are not a like-for-like comparison. Plain modal truncation
has a smaller error than both augmentations at
$3$ of the $4$ amplitudes at $P=6$%
, losing only at the largest. Here the model supplies $\btheta$ when both attachment masses and the relative-displacement force law are specified; the comparison tests the resulting directions rather than their availability from incomplete structural information.

The three-station comparison uses the departure of an exact eigenvector of the cycle-averaged tangent stiffness rather than a correction identified from a decay. It therefore tests that model-based enrichment, not a higher-rank identification pipeline. The non-local comparison instead uses a correction extracted from identified decay shapes. These two comparisons do not establish a consistent accuracy advantage over the specified static enrichment at the amplitudes and matched dimensions tested.

\section{Where the directions earn their place: a saturating spectrum}\label{sec:lattice}

We now carry the full construction through on the lattice. The system is
\eqref{eq:attached} with $\bK=\mathrm{diag}(\omega_i^2)$ the lattice spectrum,
$\bpsi$ the nonlinear station in lattice modal coordinates, and no dashpot;
the nonlinearity form is identical to the beam case by design. The lattice has
$N=24$ masses and $k_3=2$, the smaller coefficient reflecting its far softer
spectrum. Below, $u_j$ is the displacement of mass $j$ and $j_0=8$ the nonlinear
station. Reduction bases for periodic structures of this class already exist---\allowbreak{}reduced Bloch mode expansion and Bloch mode synthesis
\citep{hussein2009,krattiger2014}---\allowbreak{}but they compute linear band structure.
What is at issue here is the nonlinear forced response.
Supplementary Table~\ref{S-tab:latdef} collects the model and the simulation settings.

\subsection{Identification}

The records are five in-band releases, Eq.~\eqref{eq:release}, with $e$
calibrated for each so that the mode-1 stiffening in the first analysis window
is
$34.1\,\%$, that of the concentrated station release
(Section~\ref{sec:contrast}); %
this gives $e=0.240$--$1.07$ per mode%
, and a stiffening of
$28.5$--$35.5\,\%$ in the second window%
. Each decay runs
$6000$ time units at $\Delta t=0.05$; the first tenth is discarded as transient
and the remainder is cut into ten logarithmic windows, and leading windows are discarded while
their worst frequency gate exceeds $10\,\%$.

Each release sweeps the rms station displacement from $0.339$--$0.376$ in the first window to
$1.31$--$2.38\times10^{-3}$ in the last.
 No window is discarded
in any release: %
the worst frequency gate that can be evaluated is $1.4$--$29.8\,\%$ over all ten windows%
. %
(The window-1 mode-1 gate can be evaluated in every release.) The frequencies in the last window match their linear values
to $2.78$--$7.55\times10^{-5}$. $5$ to $11$ tracked pairs per release have
negative damping%
; their damping sign is not used to reject shapes. %
The usable sweep is a $33.9$--$34.2\,\%$ shift in the first frequency ($0.1256\to0.1682$--$0.1685$).%

Re-calibrating every release to window-2
stiffening targets of
$20$ to $34\,\%$%
, whose top-window shifts bracket that of these records, changes, release by release, whether a top window is discarded and which correction has the largest
magnitude (Supplementary Section~\ref{S-sec:latticedetail}); the forced-response tests below were not
repeated on those records.

\paragraph{The correction directions do not depend on the release} The
in-band releases do not use the location of the nonlinearity, and the
directions they return are the same from release to release. The near-linear
set $\bPhi_0$ equals the linear modes to $1-\mathrm{MAC}\le7.4\times10^{-11}$.
The correction directions agree between releases with a median
$|\bu_m^{\mathrm{res}}\cdot\bu_{m,\mathrm{ref}}^{\mathrm{res}}|$, the overlap of
a correction direction with that of a reference release, of $0.99991$ and a worst case over all ten modes of
$0.9919$. Against the four concentrated releases of Supplementary Section~\ref{S-app:contrast}---\allowbreak{}a tap at the station, a release three masses away, a release at the far
quarter of the chain and one along a random direction---\allowbreak{}%
they agree with median $0.9994$, and to $0.9794$ in every mode; the least agreement is mode~$8$, and no
mode now stands out as an exception%
. %
Mode~$8$ is also the mode on which the concentrated release at the station differs
most, and it still agrees to $0.991$ there
 (Supplementary Section~\ref{S-app:contrast}). What the construction needs is that the decay
excite the tracked modes, not that it start at the nonlinearity.

\paragraph{The containment dimension at $k=1$ is threshold-sensitive} The integer the
criterion reports is the least robust quantity here, and we report it as such.
At tolerance $0.05$ every release gives $P=8$ for $k=1$. Containment at $k=1$ depends only
on the correction of mode~$1$, whose escape above linear mode~$10$ is $0.0410$, a margin of
$15.6$--$18.0$\,\% below the tolerance%
. %
Its escape is $0.0460$--$0.0475$ at $P=8$, $0.0443$--$0.0456$ at $P=9$ and $0.0410$--$0.0422$ at $P=10$%
, so the integer $8$ records the dimension at which the retained directions first bring the
escape below the tolerance, a threshold crossing of that out-of-band floor%
. The in-band correction itself is predicted closely:
it matches the first-order static correction of Eq.~\eqref{eq:pert}, %
summed over all $24$ modes, to $\mathrm{MAC}=0.997$--$0.998$%
. Re-calibrating every release to lower and higher stiffening targets moves the integer
monotonically with amplitude (Supplementary Section~\ref{S-sec:latticedetail}).
The subspace the criterion selects is stable across releases; the
integer it reports is sensitive to amplitude, and a user should quote it with
the tolerance and the calibration attached.

\paragraph{Sensitivity to the containment tolerance} %
The retained dimensions
reported here use a tolerance of $0.05$. Tightening it to $0.02$ makes the
criterion unreachable within the ten tracked modes on the lattice, and loosening
it to $0.10$ moves the $k=1$ dimension from $P=8$ to $P=5$. The tolerance
therefore has to be stated. All five releases give the same answer at each of
the three tolerances, and at $0.10$ all $70$ re-calibrated records give
$P=5$.%

\subsection{Exchanging a mode for a correction}

The exchange test holds the total basis dimension fixed and replaces one modal
direction with one escaping correction, ranked by residual magnitude (rule MAG: the largest correction magnitude). The error is the NRMSE of the displacement at the nonlinear station; Supplementary Table~\ref{S-tab:latticefull} gives the full-field gains. The
forced response is taken at $\varOmega=0.140$, %
between the linear $\omega_1=0.1256$ and the stiffened $0.1682$--$0.1685$%
, so the operating point is in the
amplitude-dependent regime; the basis never sees it. The correction appended is
the one with the largest magnitude, which at this calibration
is mode~$2$'s in four releases and mode~$1$'s in release~$0$, whose two largest correction magnitudes differ by $0.6\,\%$%
.

One bound must be established first: the hardening forced response has a resonance jump, from its
lower to its upper branch, between $A=0.0055$ and $A=0.0060$.

At $A=0.0055$ the modal basis of dimension $P=3$--$7$ settles on the upper branch while the full model is still on the lower one;
the basis of $P-1$ shapes plus the largest-magnitude correction stays on the lower branch for $P=3$--$8$ in all $5$ releases
(station NRMSE $3.3\times10^{-6}$--$2.8\times10^{-3}$). That amplitude is therefore reported as a branch outcome and not as an accuracy: the modal-truncation errors there are branch failures and are not
entered in the gain ranges, which are within-branch comparisons at $A=0.0045$ and $A=0.0094$, where both full-model responses repeat every forcing period to $3\times10^{-10}$.
Under noise (Section~\ref{sec:noise}) the same branch test at $A=0.0055$ and $P=6$ is passed by $14$ of $25$ runs at $60$~dB and $10$ at $55$~dB with the magnitude rule, a weaker criterion than the tenfold gain of Supplementary Table~\ref{S-tab:noiserom}.%

\begin{table*}[tp]
\centering
\caption{Lattice ROM error (NRMSE in the nonlinear-station displacement) at
fixed total dimension $P$: modal truncation (\emph{modal}, the first $P$ linear modes), against $P-1$ near-linear shapes plus one
robustness correction. Amplitudes bracket the resonance jump; the lower one lies
inside the amplitude range spanned by the identification. The correction
columns are ranges over the five releases. The $+1\,\btheta$ columns replace the correction by the
model-based static-flexibility direction $\btheta=\bK^{-1}\bpsi$, which on this rank-one lattice is
parallel to a nonzero finite-amplitude static modal-derivative direction (Section~\ref{sec:transfer}); they are the same for every release
to the printed digits. The POD columns use the first $P$ proper orthogonal modes of the full
model's settled response at the same amplitude (forced: trained on the response it is compared
with) and of each release's free decay (decay: ranges over the five releases). The gain is that of the correction over modal truncation.}

\label{tab:lattice}
\footnotesize
\setlength{\tabcolsep}{3pt}
\begin{tabular}{rcccccc}
\toprule
$P$ & modal & $+1$ correction & $+1\,\btheta$ & POD, decay & POD, forced & gain\\
\midrule
\multicolumn{7}{@{}l}{$A=0.0045$ (below the jump)}\\
$3$ & $0.08437$ & $2.9$--$23\times10^{-4}$ & $4.47\times10^{-4}$ & $1.01$--$1.20$ & $5.44\times10^{-6}$ & $36.8$--$289\times$\\
$4$ & $0.06168$ & $4.3$--$15\times10^{-4}$ & $5.17\times10^{-4}$ & $1.01$--$1.25$ & $6.20\times10^{-6}$ & $42.2$--$143\times$\\
$5$ & $0.04057$ & $6.3$--$39\times10^{-5}$ & $8.29\times10^{-5}$ & $1.04$--$1.54$ & $1.12\times10^{-8}$ & $105$--$643\times$\\
$6$ & $0.03958$ & $5.0$--$44\times10^{-6}$ & $7.29\times10^{-6}$ & $1.06$--$1.62$ & $1.09\times10^{-8}$ & $920$--$7913\times$\\
$7$ & $0.03406$ & $3.9$--$36\times10^{-6}$ & $5.89\times10^{-6}$ & $1.07$--$2.01$ & $<10^{-9}$\textsuperscript{a} & $971$--$8569\times$\\
$8$ & $0.02529$ & $2.0$--$19\times10^{-6}$ & $3.04\times10^{-6}$ & $1.08$--$2.01$ & $<10^{-9}$\textsuperscript{a} & $1360$--$12583\times$\\
\midrule
\multicolumn{7}{@{}l}{$A=0.0094$ (above the jump)}\\
$3$ & $0.2355$ & $0.0109$--$0.0127$ & $0.00963$ & $0.909$--$0.993$ & $0.305$ & $18.6$--$21.5\times$\\
$4$ & $0.2782$ & $0.0107$--$0.0513$ & $0.0107$ & $0.888$--$0.992$ & $2.52\times10^{-4}$ & $5.42$--$25.8\times$\\
$5$ & $0.1191$ & $3.0$--$3.5\times10^{-3}$ & $3.07\times10^{-3}$ & $0.764$--$0.978$ & $2.48\times10^{-4}$ & $34.9$--$39.0\times$\\
$6$ & $0.1097$ & $4.6$--$4.9\times10^{-4}$ & $4.97\times10^{-4}$ & $0.732$--$0.971$ & $6.72\times10^{-5}$ & $226$--$236\times$\\
$7$ & $0.05049$ & $3.6$--$3.8\times10^{-4}$ & $3.88\times10^{-4}$ & $0.604$--$0.966$ & $2.29\times10^{-5}$ & $133$--$138\times$\\
$8$ & $0.01776$ & $3.2\times10^{-4}$ & $3.22\times10^{-4}$ & $0.603$--$0.964$ & $2.31\times10^{-5}$ & $55.5$--$55.7\times$\\%
\bottomrule
\end{tabular}
\par\smallskip
{\footnotesize \textsuperscript{a}Below the relative tolerance of the time integration,
$10^{-9}$%
; the digits of these errors are not resolved.\par}
\end{table*}

\begin{figure*}[tp]
\centering
\includegraphics[width=\linewidth]{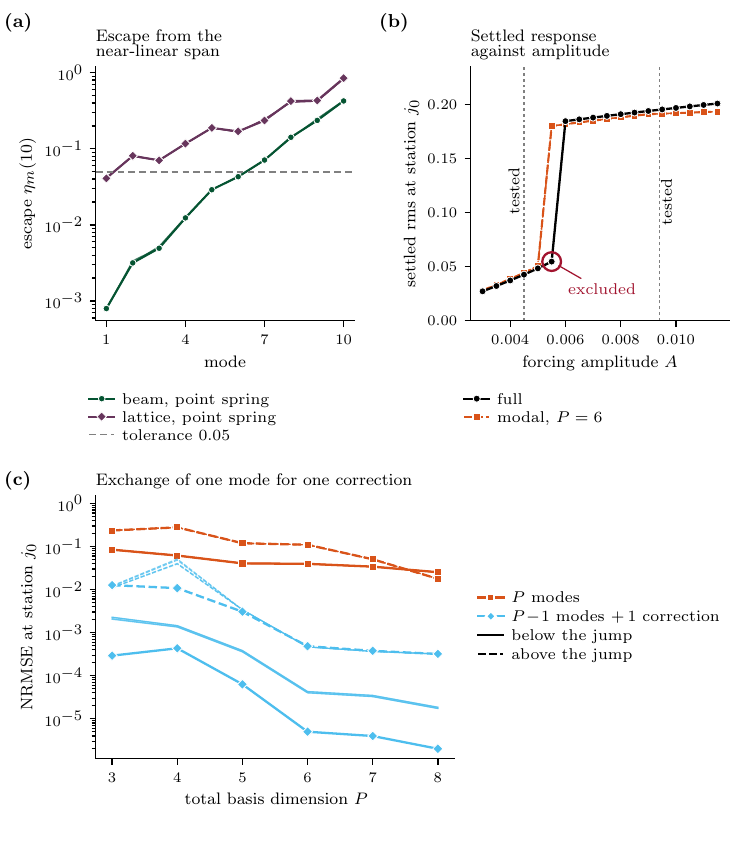}
\caption{The lattice. (a)~Escape $\eta_m(10)$ of each mode's amplitude correction
from the span of the ten near-linear shapes, for the beam and the lattice; the curves
are the in-band releases (draw~0 with markers, the others as thin lines). (b)~The resonance jump bounds the comparison: at the
circled amplitude (``excluded'') the truncated models take the opposite branch; the dashed lines (``tested'') mark the two amplitudes, below and above the jump, at which (c) is evaluated. (c)~Exchanging
one modal direction for one correction at fixed total dimension, for all five
releases. The basis never sees the forced response.}
\label{fig:lattice}
\end{figure*}

The result holds at every dimension, on both sides of the jump and in every
release, for the station displacement: replacing one additional mode by one robustness correction reduces the station error, %
by factors that grow with retained dimension below the jump, from $36.8$--$289$ at $P=3$ to
$1360$--$12583$ at $P=8$, and by $5.42$--$236\times$ above it,
where the gain is not monotone in $P$ but peaks at $P=6$%
, the
smallest gain above the jump being at $P=4$ in four releases and at $P=3$ in
the fifth (Table~\ref{tab:lattice}, Fig.~\ref{fig:lattice}).
The model-based direction $\btheta$ of the $+1\,\btheta$ column has the smaller error in $24$ of the $30$ release--dimension pairs below the jump; the identified correction is closer in the other six, all of them in release~$0$, whose correction is that of mode~$1$, and above the jump it is closer in every release from $P=6$ and in release~$0$ already at $P=5$.
Supplementary Table~\ref{S-tab:latticefull} gives the gain in the three full-field outputs; the station displacement has the largest gain of the four outputs in $47$ of the $60$ release--dimension--amplitude cells, and why was not tested.%

The direction
doing the work is one that first-order theory also supplies: once the retained
$P-1$ shapes are projected out, the ranked correction and the model-based
direction $\btheta=\bK^{-1}\bpsi$ are nearly the same vector, %
with $\mathrm{MAC}=0.9538$--$0.99993$ for $P=3$--$8$%
. Because the correction directions lie outside the span of the low-mode truncations compared
here (%
the lattice corrections first lie within $0.05$ of the span of the linear modes at $P=8$ to $23$, and exactly in it at $P=24$%
) and are obtained
from a decay that never saw the load, the free-response route supplies, at these dimensions, a direction
that those truncations lack, without the snapshots of the load that POD would need.

The two POD columns of Table~\ref{tab:lattice} bracket that comparison. Trained on the forced
response it is asked to reproduce, POD is the per-load best case: it has the smallest error of the
bases in the table in every cell except $A=0.0094$, $P=3$, and it needs that response before the
reduced model can be built. Trained on the same five free decays as the identification, POD
fails: below the jump its error exceeds unity, the error of predicting zero, in every release and
at every dimension. A post hoc diagnostic shows why.
The leading proper orthogonal modes of an equal-energy decay of this lattice mix the first linear
mode with higher ones, which lifts the lowest reduced linear frequency to
$0.145$--$0.172$, above the forcing frequency $\varOmega=0.140$ and far from
$\omega_1=0.1256$, and they retain only $0.088$--$0.438$ of the norm of the station vector $\bpsi$, against
$0.580$--$0.703$ for the forced POD. The variance of a decay with closely spaced low
frequencies does not single out the direction the load drives.%

Two limits are worth recording. Adding a \emph{second} and \emph{third}
correction, in order of magnitude, does not reliably bring the ROM closer to the full model than adding the
first. Below the jump the second helps at every dimension from $4$ to $8$ in
four of the five releases; in the fifth it does not at $P=4$ and $5$. Above the
jump the error is non-monotone in the number appended: %
at $P=5$ two corrections leave $0.1736$--$0.177$ against $0.0030$--$0.0035$ for one%
, and two
leave the ROM further from the full model than one at $P=5$ and $6$ in every release. Why the second correction does not help reliably is not established; one
possibility, not tested, is that the per-mode grading of
Section~\ref{sec:select} is clean only for the leading correction. And the lattice's correction magnitudes are modest
($0.0236$--$0.221$ over the ten tracked modes and five releases, against $0.0048$--$0.45$ for the beam)%
: the corrections point somewhere new, but their escape is small.

\subsection{Contrast: what a concentrated release reports}\label{sec:contrast}

An alternative to Eq.~\eqref{eq:release} is a release concentrated at one station. We identified one such record per structure (a tap of the attached beam; a release of the lattice from rest with modal displacements $\ba(0)=u_0\bpsi$) and four further concentrated releases on the lattice.
Three results do not depend on how the shapes are read.
First, the energy goes above the band. The tap puts $57\,\%$ of the quadratic energy above mode~10 at release and 
$73$--$89%
\,\%$ in the analysis windows; on the lattice $99.7\,\%$ of the analyzed energy lies above mode~10 and 
$97.4$--$97.5%
\,\%$ in modes~23 and~24 alone (Supplementary Fig.~\ref{S-fig:energyshares} of Supplementary Section~\ref{S-app:contrast}). The concentration is nonlinear and passes through a localized mode (a vibration confined to a few masses near the nonlinear station) above the band edge during the discarded transient.
Second, the identification of the tap fails at the top:
$4$ of sixty pairs fail the frequency gate, all in the five highest-amplitude windows, and $8$ have negative damping%
.
Third, equal station amplitude does not mean equal nonlinear engagement. The five concentrated releases reach the same rms station displacement to within $0.02\,\%$, yet the first-mode stiffening they produce in the first window ranges from 
$23\,\%$ to $35\,\%$%
, and they discard from none to two leading windows. This is why the in-band releases are calibrated on stiffening.
The shape-level results of these records, the ones most sensitive to the shape convention, are given in Supplementary Section~\ref{S-app:contrast}, together with the releases of equal energy in all modes, which reproduce the in-band lattice results and fail on the beam.

\section{Load independence}\label{sec:transfer}

The free-response route pays an accuracy penalty on the load POD is trained on.
This section quantifies what it buys in exchange. Building a basis that does see
the load is an old and deliberate design choice \citep{idelsohn1985}; what is at
issue here is what it costs to decline it.

\subsection{Which basis is under test}

One point has to be settled first, because it fixes what the experiment is
about. The near-linear shape set $\bPhi_0$ is the low-amplitude limit of the
identified shapes and approaches the realified modes of the linear system, which are its undamped normal modes when the damping is modal, as on the lattice, and depart from them through the nonproportional dashpot on the beam. On the two structures here it is close to the linear normal modes: to 
$20.6$--$71.6\times10^{-6}$ on the lattice and to the values of Section~\ref{sec:closure} on the
attached beam,
with the principal angles between the span of its leading $P$ columns and the
first $P$ linear modes below $3\times10^{-4}$ degrees at $P=4,6,8,10$. A transfer study run on $\bPhi_0$ alone therefore reproduces classical modal truncation, whatever the spectrum does. Table~\ref{tab:transfer} states that outright: a linear modal
basis reproduces the free-response row on the beam to within
$0.0201$--$0.0226$
 across all sixteen entries, the range being over the three
releases; the largest differences are on the quasi-periodic uniform load, and on the other three loads the two agree to
$2.5\times10^{-5}$%
.

Several results below inherit from the free decay only through $\bPhi_0$: the
free-response rows of Tables~\ref{tab:transfer} and~\ref{S-tab:torus},
Supplementary Fig.~\ref{S-fig:torussec}, and the bifurcation sweep of Supplementary Section~\ref{S-app:sweep}. The
in-band $\bPhi_0$ matches that of the concentrated records of
Supplementary Section~\ref{S-app:contrast} to $1-\mathrm{MAC}\le2.0\times10^{-7}$ on the beam
and $\le1.6\times10^{-11}$ on the lattice, and the free-response rows of
Table~\ref{tab:transfer} agree between the two to the printed digits, those of the uniform load lying inside
the range of the three releases.

What is \emph{not} modal truncation is the basis Section~\ref{sec:lattice}
builds---\allowbreak{}$P-1$ near-linear shapes with one robustness correction appended, the
corrections of the first five modes escaping the near-linear span by 
$4.1$ to
$19\,\%$
 on the lattice.
That is the object whose load independence is worth testing, and
Section~\ref{sec:spectrum} says where it exists.

\subsection{The attached beam: a control}

We hold the structure fixed and change only the excitation, using four loads
whose \emph{response} content differs: the reference localized pulse (which
drives modes $2,4,6,8$), a uniform pressure (modes $1,3,5,7$), and two
mode-shaped loads driving a single mode each. Relocated, broadened or smoothed pulses were not used: the resolvent (the frequency-response
operator, which strongly favors modes near the forcing frequencies) would be expected to make all four
responses dominated by the same mode, so that POD would transfer trivially; this was not tested on the beam. Each load is then
calibrated \emph{on the nonlinear response} so that all four engage the
nonlinearity equally (rms attachment displacement 
$0.157$--$0.159$
 against a
$0.1573$ target). Calibrating on the linear receptance instead misses by up to a factor of $14$ and compares amplitudes rather than
loads.

\begin{table*}[tp]
\centering
\caption{Load transfer on the attached beam. NRMSE in the attachment
displacement at matched dimension, all loads calibrated to equal nonlinear
engagement. Bold entries are at or above unit error, the error of
predicting zero. The free-response rows are those of the in-band releases; where the three
differ at the printed digits the range is given. The
modal-truncation row is the control (Section~\ref{sec:transfer}). The ensemble row
is POD over snapshots pooled across all four loads, and is not load-blind. The
uniform-load response is quasi-periodic, so its row mixes each model's offset
along the torus with basis quality; Supplementary Table~\ref{S-tab:torus} scores that load on the torus
instead, and Supplementary Section~\ref{S-sec:limitsdetail} gives its sensitivity to the transient and
to $N$. The transferred-POD entries of the uniform load at $P=4$--$8$ lie far above unit error, in a regime where the reduced model
has settled on a different response
(rms $4.03$--$4.13$ times the full model's
 at $P=4$ and $6$); their values there are sensitive to round-off
(Supplementary Section~\ref{S-sec:repro}).}
\label{tab:transfer}
\small
\setlength{\tabcolsep}{4pt}
\begin{tabular}{llcccc}
\toprule
load drives & basis & $P=4$ & $P=6$ & $P=8$ & $P=10$\\
\midrule
modes $2,4,6,8$  & free-response      & $0.308$ & $0.178$ & $0.090$ & $0.086$\\
(POD's own)      & POD, transferred   & $0.195$ & $0.094$ & $0.055$ & $0.046$\\
                 & modal truncation   & $0.3080$ & $0.1776$ & $0.0896$ & $0.0861$\\
                 & POD, ensemble      & $0.5379$ & $0.2888$ & $0.0873$ & $0.0465$\\
\midrule
modes $1,3,5,7$  & free-response      & 
$0.413$--$0.416$%
 &
$0.0829$--$0.0842$%
 & $0.058$ & $0.031$\\
                 & POD, transferred   & $\mathbf{4.697}$ & $\mathbf{4.638}$ & $\mathbf{5.312}$ & $0.356$\\
                 & POD, retrained     & $0.769$ & $0.290$ & $0.101$ & $0.057$\\
                 & modal truncation   & $0.3928$ & $0.0895$ & $0.0610$ & $0.0290$\\
                 & POD, ensemble      & $0.4321$ & $0.2996$ & $0.1701$ & $0.0396$\\
\midrule
mode $5$ only    & free-response      & $\mathbf{1.000}$ & $0.010$ & $0.0025$ & $0.0017$\\
                 & POD, transferred   & $\mathbf{1.012}$ & $\mathbf{1.012}$ & $0.035$ & $0.0032$\\
                 & POD, retrained     & $0.019$ & $0.0095$ & $0.0034$ & $0.0010$\\
                 & modal truncation   & $1.0005$ & $0.0101$ & $0.0025$ & $0.0017$\\
                 & POD, ensemble      & $1.2233$ & $0.0383$ & $0.0018$ & $0.0008$\\
\midrule
mode $9$ only    & free-response      & $\mathbf{1.000}$ & $\mathbf{1.000}$ & $\mathbf{1.000}$ & $0.0080$\\
                 & POD, transferred   & $\mathbf{1.001}$ & $\mathbf{1.001}$ & $\mathbf{1.001}$ & $\mathbf{1.001}$\\
                 & POD, retrained     & $0.020$ & $0.015$ & $0.039$ & $0.0051$\\
                 & modal truncation   & $1.0000$ & $1.0000$ & $1.0000$ & $0.0080$\\
                 & POD, ensemble      & $0.0431$ & $0.0411$ & $0.0090$ & $0.0049$\\
\bottomrule
\end{tabular}
\end{table*}

\begin{figure*}[tp]
\centering
\includegraphics[width=\linewidth]{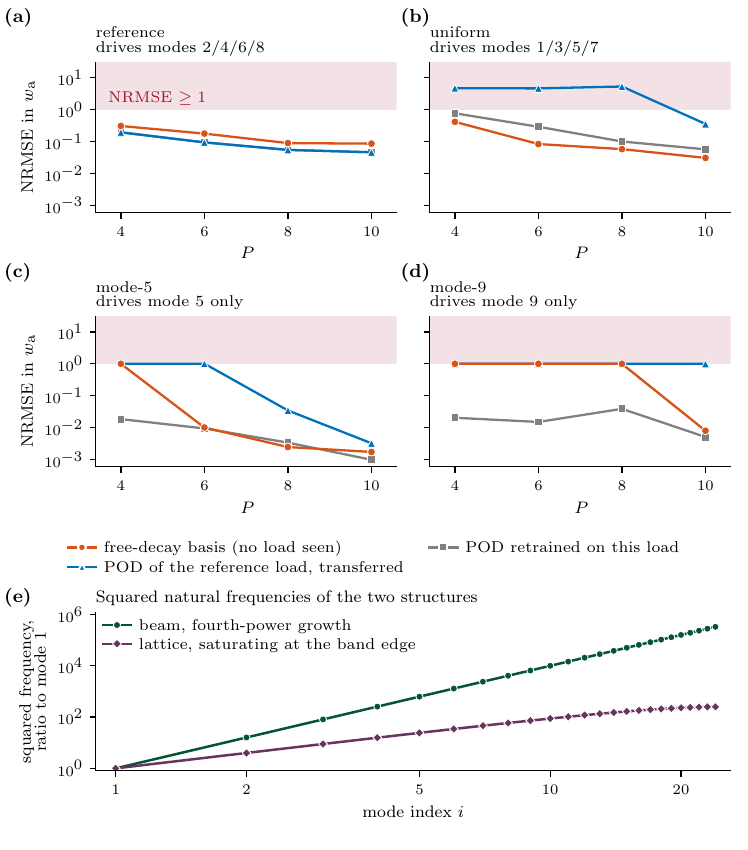}
\caption{Load transfer (a--d) and the spectral mechanism (e). The structure is
fixed; only the excitation changes, each load calibrated on the nonlinear
response to equal engagement. An unadapted POD basis trained on the reference
load and carried to a load driving different modes fails outright, while the
free-decay basis, which saw no load, holds wherever the driven mode lies inside
its retained set---\allowbreak{}though on this structure that basis is modal truncation.
It is at or above unit error in $4$ of the $16$ cases, each with the driven mode outside the
retained set.
In (a--d) the shaded band marks $\mathrm{NRMSE}\ge1$, the error of predicting zero. Panel (e) contrasts the two spectra behind Section~\ref{sec:spectrum}. The
uniform-load panel is pointwise and that response is quasi-periodic; it is
rescored on the torus in Supplementary Table~\ref{S-tab:torus}.}
\label{fig:transfer}
\end{figure*}

Read as a statement about the free-response basis, Table~\ref{tab:transfer} says
little, because on this structure that basis is modal truncation. Read as a
statement about POD it says two things. A single-load POD basis carried to a load
driving different modes fails outright: at or above unit normalized error in nine
of sixteen cases, worst
$5.31$
(Fig.~\ref{fig:transfer}). But that failure is a
property of transferring an \emph{unadapted} basis and it is avoidable---\allowbreak{}an
ensemble POD over all four loads is at or above unit error in one of sixteen.
The ensemble basis needs snapshots of every load it is used on, the target included, so it is an
information-rich reference baseline rather than a competitor, and it is not a bound (on the reference
load at $P=4$ it is further from the full model than both transferred POD and modal truncation); it
shows that the comparison is not made against a POD basis chosen to perform poorly.

\paragraph{The uniform load is quasi-periodic} Its response never repeats, so a pointwise error is not a valid
score for it. Scored instead on its torus, by the rotation number and the amplitudes of the stroboscopic lines,
every reduced model that stays on the torus reproduces the rotation number to within
$0.1$%
\,\% (the transferred POD leaves the torus through $P=8$), and the residual amplitude error of the
free-response basis at $P=10$ is truncation rather than a defect of the basis; the analysis, its table and the
stroboscopic sections are in Supplementary Section~\ref{S-sec:torusdetail}.

\subsection{The lattice: transfer of the augmented basis}

Held fixed are the structure and the temporal excitation; only the spatial
content of the load changes. The excitation is a comb of the first six harmonics
of $\varOmega=0.140$, spanning roughly the first seven lattice modes and so matching the band of
interest. Both bounds on that choice were computed: under a single harmonic every spatial load produces
a response dominated by the resonant mode and POD transfers to machine precision, so the comparison is
vacuous; under a narrow pulse train the whole band is excited and a per-load POD basis still leaves
$0.18$ at $P=8$, which we attribute, without a separate test, to the saturating spectrum. The
four loads are the nonlinear station itself, a uniform load, and two single-mode
loads; each is scaled so that the settled rms station displacement is within $2\,\%$ of
$0.0427$ (achieved 
$0.0420$--$0.0427$%
), inside the range spanned by the identification.

\begin{table*}[tp]
\centering
\caption{Load transfer on the lattice, at matched total dimension (NRMSE in the
nonlinear-station displacement). The augmented basis is $P-1$ near-linear shapes
plus the ranked robustness correction, identified from a decay that saw none of
these loads; its row is the range over the five releases. 
The other rows do not depend on the release: the flexibility row uses the near-linear shapes of the concentrated release (Section~\ref{sec:contrast}), and with those of the in-band releases its entries change by at most $0.5\,\%$ (the bold mode-$9$ entry at $P=4$) and by at most $0.1\,\%$ elsewhere.
At $P=4$ that range is set by one release of the five,
which settles on a different branch (Supplementary Section~\ref{S-sec:latticedetail}). The flexibility row
replaces the correction with the model-based static-flexibility direction $\bK^{-1}\bpsi$ at the same
dimension, so the two augmented rows differ only in the appended vector. Bold entries are at or above
unit error. 
The entries of the uniform load at $P=8$ and $10$ that are below $10^{-3}$ are given in scientific notation, because four decimals do not separate them.%
}
\label{tab:lattransfer}
\scriptsize
\setlength{\tabcolsep}{3pt}
\resizebox{\linewidth}{!}{%
\begin{tabular}{lllcccc}
\toprule
load & $A$ & basis & $P=4$ & $P=6$ & $P=8$ & $P=10$\\
\midrule
station    & $0.01022$ & modal truncation   & $0.2276$ & $0.2002$ & $0.0552$ & $0.0475$%
\\
           &             & $+1$ correction    &
$0.3771$--$\mathbf{4.9713}$ & $0.1188$--$0.1211$ & $0.0103$--$0.0138$ & $0.0034$--$0.0038$%
\\
           &             & $+1$ flexibility $\btheta$ &
$\mathbf{4.9789}$ & $0.1219$ & $0.0105$ & $0.0040$\\
           &             & POD, transferred   & $0.0782$ & $0.0030$ & $0.0042$ & $0.0018$\\
           &             & POD, ensemble      & $0.1835$ & $0.0391$ & $0.0841$ & $0.0128$%
\\
\midrule
uniform    & $0.00239$ & modal truncation   & $0.0259$ & $0.0204$ & $0.0019$ & $0.0015$%
\\
           &             & $+1$ correction    &
$0.0208$--$0.0321$ & $0.0184$--$0.0186$ & $1.6\times10^{-4}$--$3.5\times10^{-4}$ & $8.9\times10^{-5}$--$9.8\times10^{-5}$%
\\
           &             & $+1$ flexibility $\btheta$ &
$0.0798$ & $0.0186$ &%
$1.5\times10^{-4}$ & $1.0\times10^{-4}$%
\\
           &             & POD, transferred   &
$0.0138$ & $0.0031$ &%
$8.4\times10^{-4}$ & $6.4\times10^{-5}$%
\\
           &             & POD, ensemble      &
$0.0294$ & $0.0132$ & $0.0740$ & $0.0025$%
\\
\midrule
mode $5$   & $0.02892$ & modal truncation   & $\mathbf{1.0000}$ & $0.0050$ & $0.0034$ & $0.0033$%
\\
           &             & $+1$ correction    &
$0.2241$--$\mathbf{4.7740}$ & $0.0042$--$0.0045$ & $0.0064$--$0.0205$ & $0.0030$--$0.0034$%
\\
           &             & $+1$ flexibility $\btheta$ &
$\mathbf{3.4667}$%
 & $0.0046$ & $0.0050$ & $0.0035$\\
           &             & POD, transferred   & $0.4764$ & $0.0034$ & $0.0043$ & $0.0019$\\
           &             & POD, ensemble      & $0.0059$ & $0.0031$ & $0.0040$ & $0.0093$%
\\
\midrule
mode $9$   & $0.40302$ & modal truncation   & $\mathbf{1.0004}$ & $\mathbf{1.0004}$ & $\mathbf{1.0004}$ & $0.0511$%
\\
           &             & $+1$ correction    &
$\mathbf{1.8072}$--$\mathbf{6.4169}$ & $0.1135$--$0.1277$ & $0.2206$--$0.2240$ & $0.0698$--$0.0772$%
\\
           &             & $+1$ flexibility $\btheta$ &
$\mathbf{3.3080}$ & $0.1370$ & $0.2312$ & $0.0820$\\
           &             & POD, transferred   & $0.4636$ & $0.1557$ & $0.0640$ & $0.0285$\\
           &             & POD, ensemble      & $0.0535$ & $0.0509$ & $0.0830$ & $0.1932$%
\\
\bottomrule
\end{tabular}}
\end{table*}

At adequate dimension the appended correction transfers on two of the four
loads. Against modal truncation at the same total dimension %
it gains $4.0$--$5.4\times$ and $12.5$--$13.8\times$ on the station load at $P=8$ and $P=10$, and
$5.6$--$11.8\times$ and $15.3$--$16.8\times$ on the uniform load%
---\allowbreak{}loads the
decay never saw. %
On the mode-$9$ load it gains $7.8$--$8.9\times$ at $P=6$ and $4.4$--$4.6\times$ at $P=8$ but loses at
$P=10$ ($0.66$--$0.74\times$)%
; %
on the mode-$5$ load it ranges from $0.16$ to $1.19\times$ at $P\ge6$%
, so on the two single-mode
loads it neither reliably helps nor reliably hurts. At $P=4$ it is
\emph{further} from the full model than modal truncation on two of the four loads. The correction is
of no use until the retained set it augments is itself adequate, which is what
Section~\ref{sec:closure} is for. And transferred POD does not fail here as it
does on the beam---\allowbreak{}its worst case over all sixteen entries is $0.476$, with no
entry at unit error. The outright failure in Table~\ref{tab:transfer} is therefore not a property
of POD in general; whether it comes from the beam's pulse-train excitation, its
stiff spectrum, or both was not separated.

A model-based enrichment direction is available for comparison: $\btheta=\bK^{-1}\bpsi$, the standard
static enrichment for a force of known spatial distribution. It is the first load-dependent Ritz vector
\citep{wilson1982}, which, orthogonalized against the retained modes, is the
modal-truncation-augmentation vector \citep{dickens1997}, and, for a nonlinear element whose coordinate
is kept as a boundary coordinate, the shape of the static constraint mode of component mode synthesis
\citep{craig1968}. It is closed-form and load-blind, and requires a mass-normalized linear model and the
station location. It is related to a modal derivative but is not one. The static approximation of the
derivative of a mode shape $\bPsi_i$ with respect to a modal amplitude $a_j$ \citep{idelsohn1985b} is the
response $-\bK^{-1}(\partial\bK_t/\partial a_j)\bPsi_i$, with $\bK_t=\bK+\Delta\bK$ the tangent
stiffness; the full derivative adds the eigenvalue derivative, a mass term and a normalization condition.
For a purely cubic nonlinearity $\partial\bK_t/\partial a_j = 6k_3(\bpsi\cdot\ba)\psi_j\bpsi\bpsi^{\mathsf{T}}$
vanishes at the undeformed equilibrium, and evaluated away from it every such response is proportional to
$\bK^{-1}\bpsi$ when the scalar prefactor is nonzero. The tangent-force response $\bK^{-1}\Delta\bK\bPsi_1$ is a different object from this derivative. On the rank-one systems it is also parallel to $\btheta$, with reported agreement
$1-\mathrm{MAC}<10^{-15}$%
. Thus Tables~\ref{tab:lattice} and~\ref{tab:lattransfer} include the same enrichment direction as a nonzero finite-amplitude static modal derivative for this rank-one cubic attachment. For dense or multi-station nonlinearities, $\bK^{-1}\Delta\bK\bPsi_1$ need not be parallel to $-\bK^{-1}(\partial\bK_t/\partial a_j)\bPsi_i$, because the relative weights of the nonlinear-force directions differ. The comparisons in Section~\ref{sec:sep} use the tangent-force response and do not constitute a general modal-derivative comparison. Full eigenvector derivatives and quadratic-manifold reductions are not compared. If the static derivative is defined with its component along $\bPsi_i$ excluded, as consistency with invariant-manifold and normal-form reductions requires \citep{guo2026}, it is $\btheta$ with its $\bPsi_1$ component removed, which spans the same space as $\btheta$ once $\bPsi_1$ is retained, so the comparisons of Tables~\ref{tab:lattice} and~\ref{tab:lattransfer} are unchanged.
 Across the
four loads here the identified correction is closer to the full model at
nine of the twelve entries at adequate dimension ($P\ge6$ in Table~\ref{tab:lattransfer}) in four releases and ten in the fifth, by factors of $1.00$ to $1.21$. The three exceptions are the station,
uniform and mode-$5$ loads at $P=8$. At the uniform and mode-$5$ loads $\btheta$ has the
smaller error in every release, by $1.08$--$2.26$ and $1.29$--$4.13\times$; at the station load
it is smaller in $4$ of the $5$ releases, by at most $1.32\times$ (on the uniform load both bases are below $3.5\times10^{-4}$)%
. The differences are small because, once the retained shapes are
projected out, the two directions nearly coincide (Section~\ref{sec:coincide}).
Neither dominates: the identified correction is the closer choice on most
entries, the fixed model direction on the condition resembling its derivation
and on the three entries at $P=8$.

\subsection{What each stage of the route uses}

The advantage is therefore not accuracy per retained direction: POD trained on the load, a model-based
enrichment on the condition it was derived for, and an ensemble POD when the loads can be sampled in
advance were each closer to the full model in some of the comparisons above. POD trained on the load is a favorable information baseline, and its variance optimality does not make it an error-optimal Galerkin model; the static-flexibility direction, which needs the station, was closer than the identified correction in %
$24$ of the $30$ dimension--release pairs below the jump
(Section~\ref{sec:lattice}). The stages of the route use different information (Supplementary Table~\ref{S-tab:info}). The release uses the linear modal coordinates and natural frequencies. The inference of the basis from one fully observed free decay uses neither the model, nor the location of the nonlinearity, nor snapshots of the loads of interest, and yields a basis closer to the full model than modal truncation on two of four spatially distinct loads it never saw. The reduced model built on that basis is a Galerkin model and uses the governing equations, the station, the damping and the load, as any such model does. The claim is therefore about when the basis can be \emph{inferred}, not about the superiority of the route where the alternatives are available.

\paragraph{Partial sensing removes most of the gain} Every result above uses all $24$ modal coordinates. We repeated the
lattice identification with the nonlinear station unobserved, the modal coordinates obtained from a sensor array
through a modal filter, and the same exchange test (Supplementary Section~\ref{S-sec:partial}, which lists every outcome and the designs chosen after a failure). A filter
identified from the partially sensed decay could not be built. With the
filter taken from the linear model, a design added after that failure, the correction loses almost all of its fully observed gain on every array tested: below the jump at $P=6$ its
error is $236$ to $5504$ times that of the fully observed correction even with all $23$ masses except the station
sensed and the filter onto $23$ modes, and $1.0\times10^{3}$ to $1.2\times10^{5}$ times with $16$ sensors that include the station, so sensing the station does not rescue the decay route.
The loss is in the identification, not in the basis: with $12$ or $16$ sensors, $54$ to $69\,\%$ of the window--mode pairs that build the basis have no identified pole within $5\,\%$ of the mode's linear frequency, because content above the band aliases onto the sensed masses.
On the $23$-sensor array the unobserved mode~$24$ aliases into the filtered coordinates, whose energy exceeds that of the modes they represent by $17$ to $35\,\%$ in the first window; whether that aliasing or the unobserved station removes the direction was not separated.
The model route needs the location instead: with the same partially sensed shapes, the static-flexibility direction at the true station is more accurate than the identified correction in all $25$ array--release cases, but computed at the nearest sensed mass it is no more accurate than modal truncation. For the tested records and sensor arrays, partial observation removes most of the gain even when the nonlinear station is sensed. A partial-sensing protocol that preserves the fully observed performance has not been established.
These records are largely out of band (Supplementary Section~\ref{S-sec:partial}), so the result is not a test of a band-limited record.%

\section{Noise: which stage of the pipeline breaks first}\label{sec:noise}

We repeated the identification of the in-band records with zero-mean Gaussian noise, white up to the Nyquist frequency and independent between channels and samples, added to the displacement, velocity and acceleration of each modal coordinate at a set per-channel signal-to-noise ratio (SNR) of the record; everything after the record is unchanged. Supplementary Section~\ref{S-sec:noisedetail} gives the levels, the run counts and every result; three conclusions are drawn here.
The poles are the robust stage: the median frequency error of modes~1--6 stays at or below $0.76\,\%$ down to $45$~dB on both structures, and the damping half of the pole degrades first. The basis is the fragile stage, because its deflation reference is the window of lowest amplitude and therefore of lowest SNR: on the lattice the near-linear set $\bPhi_0$ is lost at $60$~dB (median worst $1-\mathrm{MAC}$ $1.000$), and the containment dimension is recovered by a majority of the seeds in $2$ of the $5$ releases at $60$~dB and in none from $50$~dB on. The reduced model inherits the loss through the selection of the correction more than through its direction: with the correction chosen by magnitude (rule MAG), a tenfold gain over modal truncation at both amplitudes of Table~\ref{tab:lattice} survives in every run at $80$ and $70$~dB and in $8$ of $25$ at $60$~dB, and with the mode known in $21$ of $25$ at $60$~dB.
The containment diagnostic is therefore an instrument for clean records.

\section{Embedding versus parameterization}\label{sec:ssm}
Section~\ref{sec:intro} framed this construction as an approximate embedding rather than a
projection onto an invariant manifold; Supplementary Section~\ref{S-sec:ssmdetail} quantifies that framing, and we state its cost here. A parameterization fitted directly to a decay must account for motion transverse to the target manifold. Faster transverse decay can make such data approach the manifold relative to motion along it; convergence to equilibrium alone does not establish this separation \citep{haller2016}.
On a Rayleigh-damped variant of the attached beam, on which a first-mode spectral submanifold is normally attracting, a degree-seven polynomial parameterization in the two spectral coordinates of the first mode reproduces the release it was fitted to within $1.3\times10^{-4}$, but its median error on eight further releases is $2.1\times10^{-2}$, a factor $158$ above the in-sample value: the map fitted here, at this order from one release, describes that release rather than the invariant manifold, a failure of one single-trajectory regression and not of spectral-submanifold identification in general. On those releases the flat subspace needs $P=2$, $3$ and $6$ modes ($4$, $6$ and $12$ states) for errors of $10^{-2}$, $10^{-3}$ and $10^{-4}$, against two states for a parameterization, which reaches those levels only if the response lies on it; the dimension cost is therefore a function of the accuracy required, not a single factor.
Invariant-foliation methods provide an alternative way to reduce trajectories with transverse content \citep{szalai2023}, introduced in \citet{szalai2020} and fitted to a single trajectory in \citet{szalai2026}, and spectral
submanifolds have been identified from free-vibration data that lie close to the manifold
\citep{szalai2017,cenedese2022}. The sizing question has model-based answers: the
spectral-quotient analysis of \citet{jain2018} returns the number of modes relevant for the
reduction, \citet{buza2021} choose the spectral subspace that carries the manifold, and
\citet{debono2026} validate candidate bases without a full-order simulation; the diagnostic of Section~\ref{sec:closure} answers the same question from a decay, with different inputs.

The attached beam does not provide the same separation of decay rates as the Rayleigh-damped comparison system. Its
distributed damping is mass-proportional---\allowbreak{}the localized dashpot makes the
total non-proportional, as Section~\ref{sec:freeid} notes, but adds only a
rank-one term---\allowbreak{}so every mode decays at a similar rate: of the full quadratic
eigenvalue problem, dashpot included, the rates over $24$ modes span only
$0.50$ to $1.50$%
. 
The checked non-resonance conditions permit a formal degree-seven construction tangent to the first eigenspace (smallest relative distance $0.24$ at orders $3$, $5$ and $7$). The slowest-decaying mode, number 17, decays $2.25$ times slower than the first, so transverse motion need not decay faster than the master motion. The degree-seven regression tested here leaves $7.9\,\%$ configuration error; this concerns that regression and those records, rather than establishing the impossibility of data-driven SSM identification.
 A spectral-submanifold reduction was not recovered from those response records in the tests made here. A model-based construction is an alternative, whereas the flat subspace requires only that the sampled response remain close to it. This is a statement about
when each route is available, not about superiority; mass-proportional damping is common enough for the
distinction to matter.
\section{Limitations}\label{sec:limits}

The identification degrades in parts of every record, and the damping half of
the pole degrades first (Section~\ref{sec:freeid}); trends in such windows should be read as trends, not
values. The in-band beam also covers a narrower nonlinear range than the concentrated tap, because energy
confined to modes~1--10 saturates the mode-1 frequency, so the beam results do not extend to the tap's top
window. The gate counts, the top windows of the tap and of the lattice, and the shape quality there are
detailed in Supplementary Section~\ref{S-sec:limitsdetail}.

The directional-containment diagnostic of Section~\ref{sec:closure} tests whether a
subspace contains the directions of the amplitude dependence the decay
identified; it is not a bound on the error of the forced response and says
nothing about modes a load drives directly. On the attached beam under a load on mode~2 alone,
the $k=1$ dimension $P=3$ (modes $1$--$3$) leaves an attachment NRMSE of
$0.0154$, while modes $\{1,2,4\}$ give $0.0046$: the mode the load needs is not
the next one in frequency. (The $k=2$ dimension, $P=5$, contains mode~4 and
gives $0.0015$.) Where the load is known, its driven modes should be
added to the retained set rather than assumed to lie inside it.

\paragraph{Number of retained modes} The nonlinear beam was computed with $N=24$ retained modes and recomputed once with $N=32$, a sensitivity check rather than a convergence study; what stays the same and what moves is detailed in Supplementary Section~\ref{S-sec:limitsdetail}. One further truncation does not establish convergence in the number of modes, and the bifurcation amplitudes reported in Supplementary Section~\ref{S-app:sweep} are those of the $N=24$ model.

\paragraph{Observability} Apart from Section~\ref{sec:noise} and the partial-sensing test of Section~\ref{sec:transfer}, every result in
this paper comes from noise-free, fully observed simulation. The decomposition
consumes displacement, velocity and acceleration at every retained coordinate,
so a measured application needs either full-state estimation or modal
filtering of a sensor array onto the tracked set. Full-state estimation was not tested; modal filtering of
a sensor array removes most of the gain on these records, and a sensor protocol that preserves it was not
found (Section~\ref{sec:transfer}). The noise study adds noise directly to the exact modal coordinates,
which is the situation after a perfect modal filter; under it the lattice identification is governed by
the signal-to-noise ratio of each mode in its own window, not by its energy share, and the basis is far
less robust than the poles (Section~\ref{sec:noise}).

Two further points were not established. We did not construct a
von K\'arm\'an or other cross-family case, so the numerator route to escape in
Section~\ref{sec:spectrum} is argued from \eqref{eq:pert} and from the
published result of \citet{stein2025}, not computed here. And both nonlinear
configurations are idealized structural models, devices for isolating a
mechanism; neither has been tested experimentally, and the lattice is the only member tested of the class of periodic and metamaterial structures that Section~\ref{sec:intro} names.

\paragraph{What the contact case does and does not support} The one-sided contact enters only through the static tangent of Section~\ref{sec:spectrum}; a ring-down of that beam does not support an identification, so the contact is reported only as a prescribed-kinematics tangent test (Supplementary Section~\ref{S-sec:limitsdetail}).

\section{Conclusions}\label{sec:concl}

\paragraph{Spectral gaps filter the corrections} For a nonlinearity at one point the shapes identified from a fully observed decay are exactly the linear resolvent applied to the attachment vector at their own fitted poles (Section~\ref{sec:coincide}), so the content of each linear mode is divided by its distance from the pole; to first order the correction scales
as $\Delta K_{im}/(\omega_m^2-\omega_i^2)$, and escape from the low modal span needs the numerator to keep
pace with the gap. For the transverse stiffness nonlinearities tested on a beam it does not, and the free-decay basis identified for the grounded spring, the one beam nonlinearity identified from a decay (the other two were tested statically), is numerically equivalent to classical modal truncation at the reported precision: the decomposition supplies a containment dimension conditional on the chosen modes and tolerance, rather than a forced-response accuracy guarantee (Sections~\ref{sec:spectrum} and~\ref{sec:closure}). A saturating spectrum, or a cross-family
coupling with a large numerator, is what lets the corrections escape. The second was not tested here; it is
the slow--fast mechanism established for the von K\'arm\'an beam \citep{jain2018,haller2017}, with which the
result of \citet{stein2025} is consistent.

\paragraph{On a lattice the corrections earn their place, and so does the model direction} The same rank-one
nonlinearity on a saturating spectrum gives shallow slopes and large escapes, and exchanging one mode for one
correction at fixed dimension cuts the station error by the factors of the abstract, from a decay that never saw
the load (Section~\ref{sec:lattice}). The direction doing the work nearly coincides with the static-flexibility direction
$\btheta=\bK^{-1}\bpsi$, as the rank-one structure of the identification implies (Section~\ref{sec:coincide}); $\btheta$ has the smaller error in most cells below the jump, while POD of the same
decays fails there; the three-station tangent-eigenvector test and the non-local identified-correction test do not establish a consistent accuracy advantage over the specified static enrichment (Section~\ref{sec:sep}). The claim the basis-inference stage of the decay route can make is availability under full-state observation---\allowbreak{}the direction without the
nonlinear model, the location of the nonlinearity or the load---\allowbreak{}not accuracy per retained direction; the reduced model built on it uses all three. Under partial sensing the identified correction loses almost all of its fully observed gain on every array tested, including one that senses the nonlinear station (Section~\ref{sec:transfer}).

\paragraph{Scope of the demonstrated contribution} The identified enrichment improves the tested lattice reductions under full-state observation. The additional comparisons use a tangent eigenvector for the three-station lattice and an identified correction for the non-local element; their conclusions apply to those respective constructions. The lattice of Section~\ref{sec:lattice}, where the identified correction earns its dimension, is a rank-one system in which the identified and static-flexibility directions nearly coincide under the reported conditions (Section~\ref{sec:coincide}). Where the tested directions differ (Section~\ref{sec:sep}), the tangent-eigenvector enrichment shows no consistent accuracy advantage on the three-station lattice, and on the non-local element, where $\btheta$ is not available without knowing the element, it is at most a partial exception, since at the larger matched dimension plain modal truncation has a smaller error than both augmentations at three of the four amplitudes.
On the present evidence the construction's demonstrated value is a
\emph{test}, from one free decay, of whether a modal truncation contains the identified directions, by a directional-containment diagnostic that is neither an
error bound nor a rule for which directions to retain, together with the spectral criterion that says, to first order and exactly at rank one, when amplitude-dependent directions can leave the low modal span at all.
The tests do not establish a consistent accuracy advantage over the specified static enrichment when the candidate directions differ; Section~\ref{sec:sep} distinguishes the three-station tangent-eigenvector test from the non-local identified-correction test.

\paragraph{Criteria, transfer and embedding} Energy closure alone is not a sufficient basis criterion: on the
benchmark of Section~\ref{sec:model},
a purely dissipation-ranked modal basis carries, at the reproduction setting $J=90$, a displacement error of $24.6\,\%$ at every $P$ from $7$ through $15$, because
mode~1, which carries the quasi-static deflection, ranks $16$th of $21$ in dissipation.
Ordering on the larger of each mode's displacement-variance and dissipation shares repairs it, and the imbalance
$\eW$ vanishes identically on any modal span of a Rayleigh-damped structure, so zero imbalance cannot establish
completeness (\ref{sec:eW}). Under a change of load the free-decay basis transfers where single-load POD
fails outright (Section~\ref{sec:transfer}); where the load is known and fixed, POD trained on it remains the closer
basis. Against a spectral-submanifold reduction the flat subspace pays in dimension but needs no expansion and no
spectral condition (Section~\ref{sec:ssm}).

\paragraph{Noise}
Under added noise set per channel, the poles survive far lower SNR than the
basis: on the lattice the containment dimension at tolerance $0.05$ is recovered in
$2$ of $5$ releases at $60$~dB and in $1$ at $55$~dB, by no majority of
releases at any level tested%
, as is the selection of the correction by magnitude; on the
beam the containment dimension at tolerance $0.10$ is recovered in all
$3$ releases at $60$~dB and in none at $50$~dB%
, and the magnitude rule
does not reliably select its leading correction at any level tested. The loss of the lattice's near-linear set at $55$~dB is a loss of pole
assignment in the lowest-amplitude window, not of shape information; reassigning the poles restores it and raises both the containment count
and the leading-correction overlap, without restoring either in every run.
The counts are of an integer that lies close to its tolerance (Supplementary Table~\ref{S-tab:noiseclo}), so those at the lower
levels are indicative.

\paragraph{Recommended procedure} Identify on a free decay spanning the amplitude range of interest, from a
release that puts comparable energy into the modes of the band of interest and none above it, windowed
logarithmically and tracked from the
low-amplitude end by shape continuity (the beam) or, where no stiffened mode passes its neighbor, by taking the lowest poles
of each window in frequency order (the lattice), which failed in the lowest-amplitude window at $55$ and $50$~dB
(Section~\ref{sec:noise}).
Validate every pole against the frequency of the response projected on its own shape and build the basis from the
\emph{shapes} only; deflate each mode's family against its lowest-amplitude shape; size the subspace with the
directional-containment diagnostic \eqref{eq:escape}, with $k$ and the tolerance fixed before the test loads are
known; and append the correction of largest magnitude only where that diagnostic shows the corrections escaping
the near-linear span. The procedure presumes the release and the observation of Supplementary
Table~\ref{S-tab:info}; a realizable release and sensor protocol was not tested.

\section*{Supplementary information}
Online Resource~1 contains the identification settings, supporting derivations, numerical verification procedures, and additional results for noise, sensing and load transfer.

\appendix
\renewcommand{\thesection}{Appendix~\Alph{section}}
\setcounter{equation}{0}\renewcommand{\theequation}{\Alph{section}.\arabic{equation}}
\renewcommand{\theHequation}{appendix.\Alph{section}.\arabic{equation}}
\renewcommand{\thetable}{\arabic{table}}\renewcommand{\thefigure}{\arabic{figure}}
\renewcommand{\floatpagefraction}{0.85}\renewcommand{\topfraction}{0.9}\renewcommand{\textfraction}{0.1}

\section{What the imbalance criterion can establish on a modal basis}\label{sec:eW}

Restricting the basis to identified shapes, as Section~\ref{sec:leak} argues
we must, changes how the energy criterion can be applied to it: the criterion is
stated in terms of dissipated energy, and the per-mode dissipation is no longer
a quantity we are willing to take from the identification.

For the modal system \eqref{eq:modal}, multiply the $i$th equation by
$\dot a_i$ and integrate over one period. In the steady state the kinetic and
potential terms are periodic and drop out, leaving
\begin{equation}
c_i\!\int_0^{T_{\mathrm p}}\!\dot a_i^2\,\mathrm{d}t \;=\; f_i\!\int_0^{T_{\mathrm p}}\! g(t)\,\dot a_i\,\mathrm{d}t ,
\label{eq:permode}
\end{equation}
that is, \emph{each mode balances its own energy input against its own
dissipation}. We verify this numerically: $\max_i|W_{\mathrm d,i}/W_{\mathrm f,i}-1|
=8.9\times10^{-16}$. The identity is an elementary consequence of proportional
damping---\allowbreak{}Rayleigh damping is diagonal in the modal basis, so the modal
equations decouple and each carries its own balance---\allowbreak{}and we claim no novelty
for it. Its consequence for sizing a modal basis is the point.

\begin{figure*}[tp]
\centering
\includegraphics[width=\linewidth]{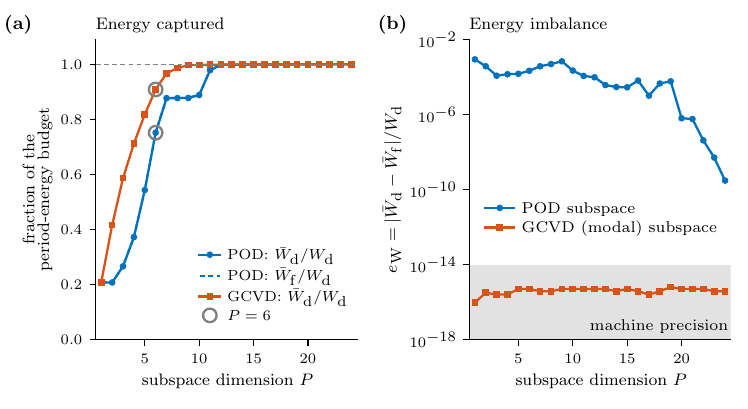}
\caption{
Energy budget per subspace dimension for the linear benchmark (viscous case, $J=90$). (a)~Fraction of
the period-energy budget captured; the rings mark $P=6$, where the GCVD subspace captures $90.9\,\%$ and the POD subspace $75.2\,\%$.
 (b)~The normalized imbalance $\eW$: on a
modal (GCVD) subspace it vanishes identically, because each mode balances its
own input against its own dissipation, so zero imbalance cannot establish
completeness.}
\label{fig:energy}
\end{figure*}

The consequence is immediate. If $\bQ$ spans any set of $P$ modal directions,
the projector is diagonal in modal coordinates and both $\Wdb$ and $\Wfb$
reduce to the same sum of per-mode terms over the retained set. Therefore
\begin{equation}
\eW(P)\equiv 0 \quad\text{on any span of modes, for every } P .
\end{equation}
Figure~\ref{fig:energy}b confirms this at machine precision: $\eW$ stays below 
$1.1\times10^{-15}$
 for every $P\le24$ on the modal/GCVD basis, at every $J$, $N$ and numerical library tested, against a maximum
of 
$8.8\times10^{-4}$
 on POD subspaces 
at $J=90$ ($5.9\times10^{-3}$ at the converged benchmark)%
.
These values are for purely mass-proportional (viscous) damping, under which every modal damping coefficient is equal. Unequal coefficients are not needed for a projector that is not onto a modal span to break the projected balance: for $\bM=\bI$, $\bK=\mathrm{diag}(1,4)$, $\bC=0.3\,\bI$ and $\bfv=(1,1)^{\mathsf{T}}\cos(0.8\,t)$, the projector onto $(1,1)^{\mathsf{T}}/\sqrt{2}$ gives $\eW=0.390$ on the exact harmonic response. With strain-rate damping $\eW$ reaches $6.4\times10^{-2}$ on the proper orthogonal subspaces at $J=90$, and on high-dimensional proper orthogonal subspaces it vanishes as well, because those converge to the modal span.%

Two conclusions follow. First, the imbalance criterion \eqref{eq:eW} cannot
establish subspace \emph{completeness}: a basis is complete, in this sense, if it
spans everything the response needs, and $\eW$ is zero for $P=1$ on a modal
basis. Nor can zero imbalance establish the absence of \emph{mixing}, because the
converse of the modal-span result does not hold. Take $\bM=\bI$,
$\bK=\mathrm{diag}(1,4)$, $\bC=\bI$, the periodic motion
$\bq=(1,2)^{\mathsf{T}}\cos t$ and the forcing it requires,
$\bfv=\ddot{\bq}+\bC\dot{\bq}+\bK\bq$: the projector onto
$(1,1)^{\mathsf{T}}/\sqrt2$ has exactly zero imbalance, although it does not commute
with $\bK$, so it superposes the two modes. What can be said is one-sided: nonzero
imbalance shows that the projected energy balance is broken. A basis mixes if its
vectors are superpositions of several modes, so that
truncating it cuts across the modes' individual energy balances. The imbalance is
nonzero on a POD subspace because a POM superposes modes whose
individual balances are then broken by truncation
\citep{feeny2002,marshall2023}, and it is informative there in that one-sided sense.
In Fig.~\ref{fig:energy}a the GCVD basis is ordered by the dissipation each mode
carries, identified from the closed-form linear steady state of
Eq.~\eqref{eq:steady}; the rule of Section~\ref{sec:freeid} against identified
dissipation concerns windows of a nonlinear decay. Ordered by dissipation alone,
this basis carries, at the reproduction setting $J=90$, a displacement error of $28$--$30\,\%$ at $P=2$--$6$ and of $24.6\,\%$ at every $P$ from $7$ through $15$,
because mode~1, which carries the quasi-static deflection, contributes $0.016\,\%$ of the dissipation and ranks $16$th of $21$;
the error falls to $0.95\,\%$ at $P=16$.%

At the converged benchmark ($J=800$) the identification matches $57$ modes, mode~1 ranks $26$th to $28$th (the two numerical environments differ), and the dissipation-ordered error stays
above $5\,\%$ until $P=26$ ($28$ in the other), where it is $0.95\,\%$; its value at $P=2$--$6$ is $28$--$30\,\%$ as before.
Mode~1 ranks low and the error plateaus until it enters, but the integers above belong to the reproduction setting.
Ordering on the larger of each mode's displacement-variance and
dissipation shares repairs it (%
$1.41\,\%$ at $P=10$ at $J=90$, with the regression shapes the same on both numerical libraries tested (Section~\ref{sec:canon}), and $1.88\,\%$ at the converged benchmark%
).
On a basis of physical modes it is uninformative by construction, and a
practitioner who applied it to a GCVD basis would conclude that $P=1$ suffices.
Second, a modal basis could instead be paired with the
energy-\emph{convergence} criterion of \citet{bhattacharyya2022}, which tests
whether $\Wdb$ has converged rather than whether it balances $\Wfb$. On the modal basis at $J=800$, that criterion selects $P=22$ at a $5\,\%$ tolerance (Supplementary Section~\ref{S-sec:reprodetail}). This is a
concrete case of the concern that motivated their second paper---\allowbreak{}that a small $\eW$ can arise without the basis being complete---\allowbreak{}reaching its extreme limit.

\section*{Statements and Declarations}

\subsection*{Data and code availability}

Every number, table and figure in this paper and its supplement is produced by the accompanying code
from the models alone; there are no measured data. The stored results files are included so that the
figures and the verification below can be regenerated without re-integrating, and the reference
environment is recorded with them (Supplementary Section~\ref{S-sec:repro}).

A verification script recomputes each quoted quantity, from the models where that is affordable and
from the stored results otherwise, and checks that the value printed in this manuscript and its
supplement matches it: $3018$ checks, no failures.
Of them, $504$ come from the parts of the script that integrate the models themselves (the in-band and concentrated releases re-integrated and re-identified; the clean in-band records re-integrated and four noisy runs re-simulated from their seeds, the other noisy identifications being re-analyzed from their stored raw results; the torus sections and the full models of the four transfer loads re-integrated), $392$ from parts that recompute quantities without integrating, from stored arrays or from records the script regenerated, and the rest compare the printed text with values computed from stored results.
 The decomposition is also implemented in the
open-source NCVD toolbox~\citep{chelidze2026ncvd}, which is separately archived and versioned; the
results here were produced by the code archived with this study, independently of the toolbox. The
study's own scripts, stored results files and verification script will be made public on submission, archived at Zenodo,
\doi{10.5281/zenodo.23851841}, and developed at \url{https://github.com/nld-uri/free-decay-reduction-basis}.

\subsection*{Author contributions}

\textbf{D.~Chelidze:} Conceptualization, Methodology, Software, Formal analysis, Investigation,
Writing -- original draft, Writing -- review \& editing, Supervision, Funding acquisition.

\textbf{D.~L.~Stein:} Conceptualization, Methodology, Software, Formal analysis, Investigation,
Writing -- original draft, Writing -- review \& editing.

\subsection*{Competing interests}

The authors declare that they have no known competing financial interests or
personal relationships that could have appeared to influence the work reported
in this paper.

\subsection*{Funding}

The authors kindly acknowledge the indirect financial support provided by the National Institute for
Undersea Vehicle Technology (NIUVT) and the Office of Naval Research (ONR) under grant number
N00014-24-1-2093.

\subsection*{Declaration of generative AI and AI-assisted technologies in the
manuscript preparation process}
During the preparation of this work the David Chelidze used Claude (Anthropic; Claude Opus 5.5 and Claude Sonnet 5.5) accessed through the Claude Science and Claude Code, in order to write and debug the analysis, verification and figure code, to design and run the numerical experiments reported here, to carry out the literature searches from which parts of the reference list were selected, and to assist in drafting, editing and restructuring the manuscript text; and OpenAI Codex in order to review the manuscript, inspect code, perform numerical checks, restructure the manuscript. After using these tools the authors reviewed and edited the content as needed. The reported results were checked with the verification script described in the section on data and code availability, and the bibliographic details of the cited references were checked against Crossref and by the authors. The authors take full responsibility for the content of the published article.

\end{document}